\PassOptionsToPackage{unicode}{hyperref}
\PassOptionsToPackage{hyphens}{url}
\documentclass[
]{article}
\usepackage{amsmath,amssymb}

\usepackage[a4paper,margin=2.45cm,headheight=14pt]{geometry}
\usepackage{mathtools}
\usepackage{titlesec}
\usepackage{setspace}
\usepackage{listings}
\usepackage{caption}
\usepackage{float}
\usepackage{enumitem}
\numberwithin{equation}{section}
\allowdisplaybreaks[2]
\titleformat{\section}{\Large\bfseries\color{black}}{\thesection}{0.8em}{}
\titleformat{\subsection}{\large\bfseries\color{black}}{\thesubsection}{0.8em}{}
\titleformat{\subsubsection}{\normalsize\bfseries\color{black}}{\thesubsubsection}{0.8em}{}
\usepackage{iftex}
\ifPDFTeX
  \usepackage[T1]{fontenc}
  \usepackage[utf8]{inputenc}
  \usepackage{textcomp} 
\else 
  \usepackage{unicode-math} 
  \defaultfontfeatures{Scale=MatchLowercase}
  \defaultfontfeatures[\rmfamily]{Ligatures=TeX,Scale=1}
\fi
\usepackage{lmodern}
\ifPDFTeX\else
\fi
\IfFileExists{upquote.sty}{\usepackage{upquote}}{}
\IfFileExists{microtype.sty}{
  \usepackage[]{microtype}
  \UseMicrotypeSet[protrusion]{basicmath} 
}{}
\makeatletter
\@ifundefined{KOMAClassName}{
  \IfFileExists{parskip.sty}{%
    \usepackage{parskip}
  }{
    \setlength{\parindent}{0pt}
    \setlength{\parskip}{6pt plus 2pt minus 1pt}}
}{
  \KOMAoptions{parskip=half}}
\makeatother
\usepackage{xcolor}
\definecolor{ReferenceBlue}{HTML}{0057B8}

\usepackage{longtable,booktabs,array}
\usepackage{calc} 
\usepackage{etoolbox}
\makeatletter
\patchcmd\longtable{\par}{\if@noskipsec\mbox{}\fi\par}{}{}
\makeatother
\IfFileExists{footnotehyper.sty}{\usepackage{footnotehyper}}{\usepackage{footnote}}
\makesavenoteenv{longtable}
\usepackage{graphicx}
\makeatletter
\def\maxwidth{\ifdim\Gin@nat@width>\linewidth\linewidth\else\Gin@nat@width\fi}
\def\maxheight{\ifdim\Gin@nat@height>\textheight\textheight\else\Gin@nat@height\fi}
\makeatother
\setkeys{Gin}{width=\maxwidth,height=\maxheight,keepaspectratio}
\makeatletter
\def\fps@figure{htbp}
\makeatother
\ifLuaTeX
  \usepackage{selnolig}  
\fi
\usepackage{bookmark}
\IfFileExists{xurl.sty}{\usepackage{xurl}}{} 
\hypersetup{
  colorlinks=true, linkcolor=black, citecolor=ReferenceBlue, urlcolor=ReferenceBlue,
  pdfcreator={LaTeX via pandoc}}

\title{\LARGE\bfseries\color{black} Bootstrapped Bayesian method for the Pearson correlation test: B-FBST approach and comparison by Monte Carlo simulation}
\author{Ahmed Hamimes\\\vspace{0.5em}
\small BIOSTIM Laboratory , Medicine Faculty Salah Boubnider Constantine 03 University\\
\small Constantine, Algeria : \texttt{ahmed.hamimes@univ-constantine3.dz}}
\date{}

\begin{document}
\color{black}
\maketitle
\vspace{-0.8em}

\section*{Summary}

This work presents a bootstrapped Bayesian method called B-FBST for testing the presence of a linear relationship between two quantitative variables. The main objective is to offer an alternative to the classical Pearson test, especially when the data do not perfectly meet the classical conditions, such as normality, the absence of extreme values, or a sufficient sample size.

The B-FBST method first constructs a posterior density of the correlation coefficient from the marginal likelihood. Next, the bootstrap is used to generate multiple versions of this density and account for sampling variability. These densities are combined to obtain a final posterior density. The FBST test is then applied to this density to calculate the e-value, which measures the evidence against the null hypothesis.

The results show that the B-FBST method generally yields good results. It is often better than, or comparable to, classical methods, particularly when the data are complex or the sample size is small. However, the results also indicate that the method should be used with caution in the case of nonlinear relationships or very weak correlations. Thus, the B-FBST method can be considered an interesting Bayesian approach for testing a linear relationship while taking into account the uncertainty of the data.

\par\noindent\textbf{Keywords} : B - FBST, Full Bayesian Significance Test, Pearson correlation , e- value, Bayesian bootstrap , marginal likelihood , Monte Carlo simulation , Pearson bootstrap.


\section{Introduction}

The study of the linear relationship between two quantitative variables is a central question in applied statistics. Pearson\textquotesingle s correlation coefficient is one of the most widely used tools for measuring the strength and direction of this relationship. Since \textcolor{ReferenceBlue}{Pearson\textquotesingle s seminal work (1895)}, this coefficient has become a benchmark in the analysis of linear associations. However, its use in a testing framework generally relies on classical assumptions, including bivariate normality, independence of observations, and the absence of influential extreme values. These conditions can be difficult to verify in real-world applications.

The classic Pearson correlation test allows us to test the hypothesis of no linear correlation using a Student\textquotesingle s t-statistic. This approach is simple and widely used, but it can become less reliable when the data exhibit non-normality, skewness, heteroscedasticity, outliers, or a small sample size. \textcolor{ReferenceBlue}{Fisher\textquotesingle s (1915)} developments on the distribution of the correlation coefficient formed an important basis for classical inference, but the practical limitations of this inference motivate the use of complementary methods.

Among these methods, the bootstrap is an important approach for assessing sampling uncertainty. Introduced by \textcolor{ReferenceBlue}{Efron (1979)}, the bootstrap allows us to approximate the variability of an estimator by resampling the observed data. This idea is particularly useful when theoretical distributions are difficult to justify or when classical assumptions are weak. Within a Bayesian framework, \textcolor{ReferenceBlue}{Rubin (1981)} proposed the Bayesian bootstrap, which relies on a random weighting of observations or estimates using weights derived from a Dirichlet distribution.

Furthermore, Bayesian inference offers another way to evaluate statistical hypotheses. Instead of basing the decision solely on a p-value, it allows the use of the parameter\textquotesingle s posterior distribution to directly measure the degree of evidence provided by the data. In this context, the Full Bayesian Significance Test (FBST), introduced by \textcolor{ReferenceBlue}{Pereira and Stern (1999)}, is a Bayesian procedure designed for testing precise hypotheses. This method relies on the concept of a tangential region and the calculation of an e-value to quantify the evidence against the hypothesis being tested.

The FBST offers several theoretical advantages. It does not require assigning an artificial positive probability to a measure-zero hypothesis and uses the posterior density defined on the complete parametric space. \textcolor{ReferenceBlue}{Pereira, Stern, and Wechsler (2008)} showed that this procedure can be interpreted as a true Bayesian test. More recent work has also shown that the FBST can be extended to more general, including nonparametric, frameworks, such as the validation of linear models using Gaussian processes \textcolor{ReferenceBlue}{( Lassance , Stern, \& Stern, 2025)}.

In this work, we propose a bootstrapped Bayesian approach called B-FBST to test for the existence of a linear correlation between two quantitative variables. The method combines three elements: the marginal likelihood of the correlation parameter, bootstrap resampling to account for sampling instability, and FBST to measure the evidence against the null hypothesis. The performance of this method is then evaluated by Monte Carlo simulation and compared to two reference approaches: the classical Pearson test and the bootstrap Pearson test.

The main objective of this article is therefore to investigate whether the B-FBST method can constitute a relevant Bayesian alternative to the classical Pearson test, particularly in situations where the classical assumptions are weakened. To this end, several simulation scenarios are considered, including normality, thick tails, contamination by extreme values, skewness, nonlinearity, small samples, heteroscedasticity, and weak correlations. This comparison allows us to evaluate the stability, robustness, and detection capacity of the proposed method.

\section{classic Pearson correlation test}

The classic Pearson correlation test is used to assess the existence of a linear association between two quantitative variables \(X\). \(Y\) Consider a sample consisting of \(n\) paired observations:

\begin{equation}\label{eq:auto001}
(x_{i},y_{i}),i = 1,\ldots,n.
\end{equation}

The strength and direction of the linear relationship between the two variables are measured by the Pearson correlation coefficient, denoted \(r\), defined by:

\begin{equation}\label{eq:auto002}
r = \frac{\sum_{i = 1}^{n}(x_{i} - \bar{x})(y_{i} - \bar{y})}{\sqrt{\sum_{i = 1}^{n}(x_{i} - \bar{x})^{2}\sum_{i = 1}^{n}(y_{i} - \bar{y})^{2}}}.
\end{equation}

This coefficient takes values between \(- 1\) and \(1\). A positive value indicates an increasing linear relationship, while a negative value indicates a decreasing linear relationship. When \(r\) is close to zero, this reflects the absence or weakness of a linear relationship between the two variables.

Pearson\textquotesingle s correlation test is based on the following null hypothesis:

\begin{equation}\label{eq:auto003}
H_{0}:\rho = 0,
\end{equation}

where \(\rho\) denotes the correlation coefficient in the population. This hypothesis means that there is no linear correlation between \(X\) and \(Y\). It is the opposite of the two-sided alternative hypothesis:

\begin{equation}\label{eq:auto004}
H_{1}:\rho \neq 0.
\end{equation}

Assuming bivariate normality of the data and independence of the observations, the test statistic associated with Pearson\textquotesingle s correlation coefficient is given by:

\begin{equation}\label{eq:auto005}
{t}_{obs} = r\sqrt{\frac{n - 2}{1 - r^{2}}}.
\end{equation}

Under this condition \(H_{0}\), this statistic follows a Student\textquotesingle s t-distribution with \(n - 2\) n degrees of freedom:

\begin{equation}\label{eq:auto006}
t_{obs} \sim t_{n - 2}.
\end{equation}

For a given significance level \(\alpha\), for example \(\alpha = 0.05\), the decision is obtained by comparing the absolute value of the observed statistic to the critical value of the Student\textquotesingle s t-distribution:

\begin{equation}\label{eq:auto007}
t_{crit} = t_{1 - \alpha/2,n - 2}.
\end{equation}

The decision rule is therefore as follows:

\begin{equation}\label{eq:auto008}
 \mid t_{obs} \mid > t_{crit}.
\end{equation}

When this condition is met, the null hypothesis is rejected, and we conclude that there is a statistically significant linear correlation between the two variables. Otherwise, the null hypothesis is not rejected, meaning that the data do not provide sufficient evidence to support the existence of a linear relationship.

Thus, the classic Pearson correlation test provides a simple procedure for assessing the significance of a linear association. However, this approach is highly dependent on the assumptions of normality, linearity, and the absence of influential extreme values. These limitations justify the interest in complementary methods, particularly bootstrap and Bayesian approaches, capable of evaluating the stability and strength of the observed correlation.

\section{Bayesian correlation}

Consider a sample of \(n\) paired observations:

\begin{equation}\label{eq:auto009}
(x_{i},y_{i}),i = 1,\ldots,n.
\end{equation}

We assume that the couple \(\left( X_{i},Y_{i} \right)\) follows a bivariate normal distribution with mean:

\begin{equation}\label{eq:auto010}
\left( \begin{array}{r}
\mu_{x} \\
\mu_{y}
\end{array} \right)
\end{equation}

and covariance matrix:

\begin{equation}\label{eq:auto011}
\Sigma = \begin{pmatrix}
\sigma_{x}^{2} & \rho\sigma_{x}\sigma_{y} \\
\rho\sigma_{x}\sigma_{y} & \sigma_{y}^{2}
\end{pmatrix}, - 1 < \rho < 1.
\end{equation}

In this matrix, \(\sigma_{x}^{2}\) and \(\sigma_{y}^{2}\) represent the respective variances of \(X\) and \(Y\), while \(\rho\) denotes the correlation coefficient between the two variables.

The probability density function of a bivariate normal distribution is given by:

\begin{equation}\label{eq:auto012}
f\left( x_{i},y_{i}\mid\mu_{x},\mu_{y},\sigma_{x},\sigma_{y},\rho \right) = \frac{1}{2\pi \mid \Sigma \mid^{\frac{1}{2}}}\exp{\left\lbrack - \frac{1}{2}D_{i}^{\top}\Sigma^{- 1}D_{i} \right\rbrack,}
\end{equation}

Or :

\begin{equation}\label{eq:auto013}
D_{i} = \left( \begin{array}{r}
x_{i} - \mu_{x} \\
y_{i} - \mu_{y}
\end{array} \right).
\end{equation}

Therefore, we need to determine the determinant \(\mid \Sigma \mid\) and the inverse \(\Sigma^{- 1}\).

We have:

\begin{equation}\label{eq:auto014}
\Sigma = \begin{pmatrix}
\sigma_{x}^{2} & \rho\sigma_{x}\sigma_{y} \\
\rho\sigma_{x}\sigma_{y} & \sigma_{y}^{2}
\end{pmatrix}.
\end{equation}

The determinant of \(\Sigma\ \) is:

\begin{equation}\label{eq:auto015}
\mid \Sigma \mid = \sigma_{x}^{2}\sigma_{y}^{2} - (\rho\sigma_{x}\sigma_{y})^{2}.
\end{equation}

SO :

\begin{equation}\label{eq:auto016}
\mid \Sigma \mid = \sigma_{x}^{2}\sigma_{y}^{2} - \rho^{2}\sigma_{x}^{2}\sigma_{y}^{2}.
\end{equation}

By factoring, we obtain:

\begin{equation}\label{eq:auto017}
\mid \Sigma \mid = \sigma_{x}^{2}\sigma_{y}^{2}(1 - \rho^{2}).
\end{equation}

So :

\begin{equation}\label{eq:auto018}
\mid \Sigma \mid^{1/2} = \sigma_{x}\sigma_{y}(1 - \rho^{2})^{1/2}.
\end{equation}

The normalization factor then becomes:

\begin{equation}\label{eq:auto019}
\frac{1}{2\pi \mid \Sigma \mid^{1/2}} = \frac{1}{2\pi\sigma_{x}\sigma_{y}(1 - \rho^{2})^{1/2}}.
\end{equation}

Let\textquotesingle s now calculate the inverse of \(\Sigma\). For a matrix:

\begin{equation}\label{eq:auto020}
A = \begin{pmatrix}
a & b \\
c & d
\end{pmatrix},
\end{equation}

It is worth remembering that:

\begin{equation}\label{eq:auto021}
A^{- 1} = \frac{1}{ad - bc}\begin{pmatrix}
d & - b \\
 - c & a
\end{pmatrix}.
\end{equation}

In our case:

\begin{equation}\label{eq:auto022}
{a = \sigma_{x}^{2},b = \rho\sigma_{x}\sigma_{y},
}{c = \rho\sigma_{x}\sigma_{y},d = \sigma_{y}^{2}.}
\end{equation}

Therefore, we obtain:

\begin{equation}\label{eq:auto023}
\Sigma^{- 1} = \frac{1}{\sigma_{x}^{2}\sigma_{y}^{2}(1 - \rho^{2})}\begin{pmatrix}
\sigma_{y}^{2} & - \rho\sigma_{x}\sigma_{y} \\
 - \rho\sigma_{x}\sigma_{y} & \sigma_{x}^{2}
\end{pmatrix}.
\end{equation}

After simplification, this gives:

\begin{equation}\label{eq:auto024}
\Sigma^{- 1} = \frac{1}{1 - \rho^{2}}\begin{pmatrix}
\frac{1}{\sigma_{x}^{2}} & - \frac{\rho}{\sigma_{x}\sigma_{y}} \\
 - \frac{\rho}{\sigma_{x}\sigma_{y}} & \frac{1}{\sigma_{y}^{2}}
\end{pmatrix}.
\end{equation}

The quadratic form is written:

\begin{equation}\label{eq:auto025}
D_{i}^{\top}\Sigma^{- 1}D_{i}.
\end{equation}

By substituting \(D_{i}\) and \(\Sigma^{- 1}\), we obtain:

\begin{equation}\label{eq:auto026}
D_{i}^{\top}\Sigma^{- 1}D_{i} = \frac{1}{1 - \rho^{2}}\left\lbrack \frac{\left( x_{i} - \mu_{x} \right)^{2}}{\sigma_{x}^{2}} - \frac{2\rho(x_{i} - \mu_{x})(y_{i} - \mu_{y})}{\sigma_{x}\sigma_{y}} + \frac{\left( y_{i} - \mu_{y} \right)^{2}}{\sigma_{y}^{2}} \right\rbrack.
\end{equation}

Therefore, the density of an observation \(\left( x_{i},y_{i} \right)\) becomes:

\begin{equation}\label{eq:auto027}
\begin{aligned} &{f(x_{i},y_{i} \mid \mu_{x},\mu_{y},\sigma_{x},\sigma_{y},\rho) = \frac{1}{2\pi\sigma_{x}\sigma_{y}(1 - \rho^{2})^{1/2}}
}\\
&\times \exp\left\lbrack - \frac{1}{2(1 - \rho^{2})}\left( \frac{\left( x_{i} - \mu_{x} \right)^{2}}{\sigma_{x}^{2}} - \frac{2\rho(x_{i} - \mu_{x})(y_{i} - \mu_{y})}{\sigma_{x}\sigma_{y}} + \frac{\left( y_{i} - \mu_{y} \right)^{2}}{\sigma_{y}^{2}} \right) \right\rbrack.
\end{aligned}
\end{equation}

Since the observations are assumed to be independent, the likelihood of the complete sample is the product of the individual densities:

\begin{equation}\label{eq:auto028}
L(\mu_{x},\mu_{y},\sigma_{x},\sigma_{y},\rho \mid x,y) = \prod_{i = 1}^{n}{f(}x_{i},y_{i} \mid \mu_{x},\mu_{y},\sigma_{x},\sigma_{y},\rho).
\end{equation}

So :

\begin{equation}\label{eq:auto029}
{L = \prod_{i = 1}^{n}\frac{1}{2\pi\sigma_{x}\sigma_{y}(1 - \rho^{2})^{1/2}}
}{ \times \prod_{i = 1}^{n}{\exp}\left\lbrack - \frac{1}{2(1 - \rho^{2})}\left( \frac{\left( x_{i} - \mu_{x} \right)^{2}}{\sigma_{x}^{2}} - \frac{2\rho(x_{i} - \mu_{x})(y_{i} - \mu_{y})}{\sigma_{x}\sigma_{y}} + \frac{\left( y_{i} - \mu_{y} \right)^{2}}{\sigma_{y}^{2}} \right) \right\rbrack.}
\end{equation}

The product of the constants gives:

\begin{equation}\label{eq:auto030}
\prod_{i = 1}^{n}\frac{1}{2\pi\sigma_{x}\sigma_{y}(1 - \rho^{2})^{1/2}} = (2\pi)^{- n}(\sigma_{x}\sigma_{y})^{- n}(1 - \rho^{2})^{- n/2}.
\end{equation}

Furthermore, the product of exponentials can be written as the exponential of a sum:

\begin{equation}\label{eq:auto031}
\prod_{i = 1}^{n}e^{a_{i}} = e^{\sum_{i = 1}^{n}a_{i}}.
\end{equation}

We then obtain:

\begin{equation}\label{eq:auto032}
\begin{aligned} &{L = (2\pi)^{- n}(\sigma_{x}\sigma_{y})^{- n}(1 - \rho^{2})^{- n/2}
}\\
&\times \exp\left\lbrack - \frac{1}{2(1 - \rho^{2})}\sum_{i = 1}^{n}\left( \frac{\left( x_{i} - \mu_{x} \right)^{2}}{\sigma_{x}^{2}} - \frac{2\rho(x_{i} - \mu_{x})(y_{i} - \mu_{y})}{\sigma_{x}\sigma_{y}} + \frac{\left( y_{i} - \mu_{y} \right)^{2}}{\sigma_{y}^{2}} \right) \right\rbrack.\end{aligned}
\end{equation}

Since the term \((2\pi)^{- n}\) does not depend on the parameters \(\rho\) and \(\sigma_{x}\), \(\sigma_{y}\) it can be absorbed into the constant of proportionality. The likelihood is therefore written as:

\begin{equation}\label{eq:auto033}
\begin{aligned} &{L \propto (\sigma_{x}\sigma_{y})^{- n}(1 - \rho^{2})^{- n/2}
}\\
&\times \exp\left\lbrack - \frac{1}{2(1 - \rho^{2})}\sum_{i = 1}^{n}\left( \frac{\left( x_{i} - \mu_{x} \right)^{2}}{\sigma_{x}^{2}} - \frac{2\rho(x_{i} - \mu_{x})(y_{i} - \mu_{y})}{\sigma_{x}\sigma_{y}} + \frac{\left( y_{i} - \mu_{y} \right)^{2}}{\sigma_{y}^{2}} \right) \right\rbrack.
\end{aligned}
\end{equation}

We now eliminate the averages \(\mu_{x}\) and \(\mu_{y}\). To do this, we introduce the empirical averages:

\begin{equation}\label{eq:auto034}
\bar{x} = \frac{1}{n}\sum_{i = 1}^{n}x_{i},\bar{y} = \frac{1}{n}\sum_{i = 1}^{n}y_{i}.
\end{equation}

We then define the following centered sums:

\begin{equation}\label{eq:auto035}
{S_{xx} = \sum_{i = 1}^{n}(x_{i} - \bar{x})^{2},
}{S_{yy} = \sum_{i = 1}^{n}(y_{i} - \bar{y})^{2},
}{S_{xy} = \sum_{i = 1}^{n}(x_{i} - \bar{x})(y_{i} - \bar{y}).}
\end{equation}

After eliminating the means, the quadratic part dependent on the data becomes:

\begin{equation}\label{eq:auto036}
\frac{S_{xx}}{\sigma_{x}^{2}} - \frac{2\rho S_{xy}}{\sigma_{x}\sigma_{y}} + \frac{S_{yy}}{\sigma_{y}^{2}}.
\end{equation}

Eliminating the two averages also results in the powers changing from \(n\) to \(n - 1\). Thus:

\begin{equation}\label{eq:auto037}
\left( \sigma_{x}\sigma_{y} \right)^{- n}
\end{equation}

becomes :

\begin{equation}\label{eq:auto038}
\left( \sigma_{x}\sigma_{y})^{- (n - 1)} \right.,
\end{equation}

And :

\begin{equation}\label{eq:auto039}
\left( 1 - \rho^{2} \right)^{- n/2}
\end{equation}

becomes :

\begin{equation}\label{eq:auto040}
\left( 1-\rho^{2})^{- (n - 1)/2}. \right.\
\end{equation}

We finally obtain the reduced likelihood:

\begin{equation}\label{eq:auto041}
{L(\rho,\sigma_{x},\sigma_{y} \mid x,y) \propto (\sigma_{x}\sigma_{y})^{- (n - 1)}(1 - \rho^{2})^{- (n - 1)/2}
}{ \times \exp\left\lbrack - \frac{1}{2\left( 1 - \rho^{2} \right)}\left( \frac{S_{xx}}{\sigma_{x}^{2}} - \frac{2\rho S_{xy}}{\sigma_{x}\sigma_{y}} + \frac{S_{yy}}{\sigma_{y}^{2}} \right) \right\rbrack.}
\end{equation}

This expression corresponds to the likelihood of the bivariate normal model after eliminating the mean parameters \(\mu_{x}\) and \(\mu_{y}\). It will then serve as the starting point for integrating the scale parameters \(\sigma_{x}\) and \(\sigma_{y}\), in order to obtain a marginal likelihood depending solely on the correlation coefficient \(\rho\).

In order to eliminate the scaling parameters \(\sigma_{x}\) and \(\sigma_{y}\), we introduce the following change of variables:

\begin{equation}\label{eq:auto042}
a = \frac{\sqrt{S_{xx}}}{\sigma_{x}},b = \frac{\sqrt{S_{yy}}}{\sigma_{y}}.
\end{equation}

This change simplifies the terms in the exponential function. Indeed, we obtain:

\begin{equation}\label{eq:auto043}
\frac{S_{xx}}{\sigma_{x}^{2}} = a^{2},
\end{equation}

And :

\begin{equation}\label{eq:auto044}
\frac{S_{yy}}{\sigma_{y}^{2}} = b^{2}.
\end{equation}

Furthermore, since the empirical correlation coefficient is defined by:

\begin{equation}\label{eq:auto045}
r = \frac{S_{xy}}{\sqrt{S_{xx}S_{yy}}},
\end{equation}

we have:

\begin{equation}\label{eq:auto046}
S_{xy} = r\sqrt{S_{xx}S_{yy}}.
\end{equation}

So :

\begin{equation}\label{eq:auto047}
\frac{S_{xy}}{\sigma_{x}\sigma_{y}} = r\frac{\sqrt{S_{xx}}}{\sigma_{x}}\frac{\sqrt{S_{yy}}}{\sigma_{y}}.
\end{equation}

SO :

\begin{equation}\label{eq:auto048}
\frac{S_{xy}}{\sigma_{x}\sigma_{y}} = rab.
\end{equation}

The quantity in the exponential function then becomes:

\begin{equation}\label{eq:auto049}
\frac{S_{xx}}{\sigma_{x}^{2}} - \frac{2\rho S_{xy}}{\sigma_{x}\sigma_{y}} + \frac{S_{yy}}{\sigma_{y}^{2}} = a^{2} - 2\rho rab + b^{2}.
\end{equation}

After this change of variables, and by absorbing into the constant the terms that do not depend on \(\rho\), the marginal likelihood can be written in the form:

\begin{equation}\label{eq:auto050}
L(\rho \mid r) \propto (1 - \rho^{2})^{- \frac{n - 1}{2}}\int_{0}^{+ \infty}{\int_{0}^{+ \infty}a^{n - 2}}b^{n - 2}\exp\left\lbrack - \frac{a^{2} - 2\rho rab + b^{2}}{2(1 - \rho^{2})} \right\rbrack da\,db.
\end{equation}

We then perform a second change of variables to separate the two variables of integration. We define:

\begin{equation}\label{eq:auto051}
a = qb,
\end{equation}

Or :

\begin{equation}\label{eq:auto052}
q > 0.
\end{equation}

The Jacobian of this change of variables gives:

\begin{equation}\label{eq:auto053}
da\,db = b\,dq\,db.
\end{equation}

By replacing \(a\) with \(qb\), the quadratic form becomes:

\begin{equation}\label{eq:auto054}
a^{2} - 2\rho rab + b^{2} = (qb)^{2} - 2\rho r(qb)b + b^{2}.
\end{equation}

SO :

\begin{equation}\label{eq:auto055}
a^{2} - 2\rho rab + b^{2} = q^{2}b^{2} - 2\rho rqb^{2} + b^{2}.
\end{equation}

We factor out \(b^{2}\):

\begin{equation}\label{eq:auto056}
a^{2} - 2\rho rab + b^{2} = b^{2}(q^{2} - 2\rho rq + 1).
\end{equation}

Moreover :

\begin{equation}\label{eq:auto057}
a^{n - 2}b^{n - 2} = (qb)^{n - 2}b^{n - 2} = q^{n - 2}b^{2n - 4}.
\end{equation}

Taking the Jacobian into account \(b\), we obtain:\(q^{n - 2}b^{2n - 4} \times b = q^{n - 2}b^{2n - 3}.\)

Thus, plausibility becomes:

\begin{equation}\label{eq:auto058}
L(\rho \mid r) \propto (1 - \rho^{2})^{- \frac{n - 1}{2}}\int_{0}^{+ \infty}{\int_{0}^{+ \infty}q^{n - 2}}b^{2n - 3}\exp\left\lbrack - \frac{b^{2}(q^{2} - 2\rho rq + 1)}{2(1 - \rho^{2})} \right\rbrack db\,dq.
\end{equation}

We now integrate with respect to \(b\). To do this, we set:

\begin{equation}\label{eq:auto059}
A = \frac{q^{2} - 2\rho rq + 1}{2(1 - \rho^{2})}.
\end{equation}

The complete work \(b\) then becomes:

\begin{equation}\label{eq:auto060}
\int_{0}^{+ \infty}b^{2n - 3}e^{- Ab^{2}}\,db.
\end{equation}

We use the classic formula:

\begin{equation}\label{eq:auto061}
\int_{0}^{+ \infty}b^{2n - 3}e^{- Ab^{2}}\,db = \frac{1}{2}A^{- (n - 1)}\Gamma(n - 1).
\end{equation}

As :

\begin{equation}\label{eq:auto062}
A = \frac{q^{2} - 2\rho rq + 1}{2(1 - \rho^{2})},
\end{equation}

we have:

\begin{equation}\label{eq:auto063}
A^{- (n - 1)} = \left\lbrack \frac{q^{2} - 2\rho rq + 1}{2(1 - \rho^{2})} \right\rbrack^{- (n - 1)}.
\end{equation}

SO :

\begin{equation}\label{eq:auto064}
A^{- (n - 1)} = \lbrack 2(1 - \rho^{2})\rbrack^{n - 1}(q^{2} - 2\rho rq + 1)^{- (n - 1)}.
\end{equation}

By substituting into the likelihood, the constants that do not depend on \(\rho\) are absorbed into the proportionality. We obtain:

\begin{equation}\label{eq:auto065}
L(\rho \mid r) \propto (1 - \rho^{2})^{- \frac{n - 1}{2}}(1 - \rho^{2})^{n - 1}\int_{0}^{+ \infty}q^{n - 2}(q^{2} - 2\rho rq + 1)^{- (n - 1)}dq.
\end{equation}

Gold :

\begin{equation}\label{eq:auto066}
- \frac{n - 1}{2} + (n - 1) = \frac{n - 1}{2}.
\end{equation}

So :

\begin{equation}\label{eq:auto067}
L(\rho \mid r) \propto (1 - \rho^{2})^{\frac{n - 1}{2}}I(\rho,r),
\end{equation}

Or :

\begin{equation}\label{eq:auto068}
I(\rho,r) = \int_{0}^{+ \infty}q^{n - 2}(q^{2} - 2\rho rq + 1)^{- (n - 1)}dq.
\end{equation}

Up to this point, the reasoning is correct. It now remains to approximate the integral:

\begin{equation}\label{eq:auto069}
I(\rho,r) = \int_{0}^{+ \infty}q^{n - 2}(q^{2} - 2\rho rq + 1)^{- (n - 1)}dq.
\end{equation}

The trinomial is rewritten as follows:

\begin{equation}\label{eq:auto070}
q^{2} - 2\rho rq + 1 = (q - 1)^{2} + 2q(1 - \rho r).
\end{equation}

The integral is primarily influenced by the values of \(q\) near the dominant point. In this approximation, this dominant point is located around:

\begin{equation}\label{eq:auto071}
q \approx 1.
\end{equation}

Thus, in the term \(2q(1 - \rho r)\), we locally replace \(q\) with \(1\). We then obtain:

\begin{equation}\label{eq:auto072}
2q(1 - \rho r) \approx 2(1 - \rho r).
\end{equation}

Therefore :

\begin{equation}\label{eq:auto073}
q^{2} - 2\rho rq + 1 \approx (q - 1)^{2} + 2(1 - \rho r).
\end{equation}

Now we ask:

\begin{equation}\label{eq:auto074}
t = q - 1.
\end{equation}

The integral then becomes approximately:

\begin{equation}\label{eq:auto075}
I(\rho,r) \approx \int_{- \infty}^{+ \infty}\left\lbrack t^{2} + 2(1 - \rho r) \right\rbrack^{- (n - 1)}dt.
\end{equation}

Extending the bounds of the integral to \(- \infty\) and \(+ \infty\) corresponds to a Laplace approximation. It is based on the idea that the main contribution of the integral comes from the neighborhood of \(q = 1\), that is, from the neighborhood of \(t = 0\).

Let\textquotesingle s state:

\begin{equation}\label{eq:auto076}
c^{2} = 2(1 - \rho r).
\end{equation}

SO :

\begin{equation}\label{eq:auto077}
I(\rho,r) \approx \int_{- \infty}^{+ \infty}(t^{2} + c^{2})^{- (n - 1)}dt.
\end{equation}

We then use the classic asymptotic formula:

\begin{equation}\label{eq:auto078}
\int_{- \infty}^{+ \infty}(t^{2} + c^{2})^{- m}dt \propto c^{- 2m + 1}.
\end{equation}

Here :

\begin{equation}\label{eq:auto079}
m = n - 1.
\end{equation}

SO :

\begin{equation}\label{eq:auto080}
I(\rho,r) \propto c^{- 2(n - 1) + 1}.
\end{equation}

So :

\begin{equation}\label{eq:auto081}
I(\rho,r) \propto c^{- 2n + 3}.
\end{equation}

Gold :

\begin{equation}\label{eq:auto082}
c^{2} = 2(1 - \rho r).
\end{equation}

SO :

\begin{equation}\label{eq:auto083}
c^{- 2n + 3} = (c^{2})^{- n + \frac{3}{2}}.
\end{equation}

Therefore :

\begin{equation}\label{eq:auto084}
I(\rho,r) \propto \lbrack 2(1 - \rho r)\rbrack^{- n + \frac{3}{2}}.
\end{equation}

The postman:

\begin{equation}\label{eq:auto085}
2^{- n + \frac{3}{2}}
\end{equation}

since it does not depend on \(\rho\), it can therefore be absorbed into the constant of proportionality. We then obtain:

\begin{equation}\label{eq:auto086}
I(\rho,r) \propto (1 - \rho r)^{- n + \frac{3}{2}}.
\end{equation}

Which can also be written as:

\begin{equation}\label{eq:auto087}
I(\rho,r) \propto (1 - r\rho)^{- \left( n-\frac{3}{2} \right)}.
\end{equation}

But we had:

\begin{equation}\label{eq:auto088}
L(\rho \mid r) \propto (1 - \rho^{2})^{\frac{n - 1}{2}}I(\rho,r).
\end{equation}

Substituting \(I(\rho,r)\) its approximation, we obtain:

\begin{equation}\label{eq:auto089}
L(\rho \mid r) \propto (1 - \rho^{2})^{\frac{n - 1}{2}}(1 - r\rho)^{- \left( n-\frac{3}{2} \right)}.
\end{equation}

Finally, the approximate marginal likelihood of the correlation coefficient \(\rho\) is:

\begin{equation}\label{eq:auto090}
L(\rho \mid r) \propto (1 - \rho^{2})^{\frac{n - 1}{2}}(1 - r\rho)^{- \left( n-\frac{3}{2} \right)}.
\end{equation}

\section{The Full Bayesian Significance Test (FBST) method}
\subsection{General framework of the Full Bayesian Significance Test}

The Full Bayesian Significance Test (FBST) is a Bayesian method used to test precise hypotheses. A precise hypothesis imposes an exact restriction on a parameter or set of parameters. It is generally written as:

\begin{equation}\label{eq:auto091}
H:\theta \in \Theta_{H},
\end{equation}

where \(\theta\) is the unknown parameter, \(\Theta\) the parametric space and \(\Theta_{H}\) the subset defined by the hypothesis.

The main idea of FBST is to evaluate the evidence against the hypothesis \(H\) based on the posterior density. After observing the data \(x\), this density is given by:

\begin{equation}\label{eq:auto092}
g_{x}(\theta) = g(\theta \mid x) \propto g(\theta)L_{x}(\theta),
\end{equation}

where \(g(\theta)\) is the a priori density and \(L_{x}(\theta)\) the likelihood?

The FBST does not artificially assign a positive probability to the precise hypothesis. Rather, it compares the posterior density under the hypothesis with other possible values of the parameter. This approach allows for the treatment of zero-measurement hypotheses within a fully Bayesian framework.

First, we define:

\begin{equation}\label{eq:auto093}
g^{*} = \underset{\theta \in \Theta_{H}}{\sup}g_{x}(\theta).
\end{equation}

Next, we construct the tangential region:

\begin{equation}\label{eq:auto094}
T = \{\theta \in \Theta:g_{x}(\theta) > g^{*}\}.
\end{equation}

This region contains the parameter values that are more supported by the data than those belonging to the hypothesis \(H\).

The evidence against this \(H\) is then \footnote{To calculate this quantity:

  \begin{equation}\label{eq:auto095}
\bar{ev}(H) = \int_{T}^{}g_{x}(\theta)\,d\theta,
\end{equation}

  It can be written using an indicator function:

  \begin{equation}\label{eq:auto096}
\bar{ev}(H) = \int_{\Theta}^{}I\left\lbrack g_{x}(\theta) > g^{*} \right\rbrack g_{x}(\theta)\,d\theta.
\end{equation}

  Or :

  \begin{equation}\label{eq:auto097}
T = \{\theta \in \Theta:g_{x}(\theta) > g^{*}\}.
\end{equation}

  So the integral over \(T\) becomes an integral over the whole space \(\Theta\), but only the values that belong to \(T\) are counted.

  In Bayesian software such as OpenB \textbf{UGS, WinBUGS or JAGS, this indicator function can be represented by the step() function.}}:

\begin{equation}\label{eq:auto098}
\bar{ev}(H) = \int_{T}^{}g_{x}(\theta)\,d\theta.
\end{equation}

The e-value associated with \(H\) is defined by:

\begin{equation}\label{eq:auto099}
EV(H) = 1 - \bar{ev}(H).
\end{equation}

Thus, the \(EV(H)\) weaker the value, the stronger the evidence against the hypothesis being tested. FBST therefore relies on two operations: maximizing the a posteriori density under the hypothesis, and then integrating this density over the tangential region.

Recent work shows that FBST can also be used in non-parametric frameworks, particularly for validating linear models using Gaussian processes. This demonstrates that the method can be extended beyond classical parametric models.

\subsection{FBST for testing a point hypothesis}

A specific hypothesis fixes an exact value for the parameter. It is written:

\begin{equation}\label{eq:auto100}
H_{0}:\theta = \theta_{0}.
\end{equation}

In this case, the space defined by the hypothesis is:

\begin{equation}\label{eq:auto101}
\Theta_{H_{0}} = \{\theta_{0}\}.
\end{equation}

Since the parameter is continuous, this point has a probability of zero. However, the FBST allows us to test this hypothesis without assigning it an artificial probability mass.

The maximum density under the assumption is simply:

\begin{equation}\label{eq:auto102}
g^{*} = g_{x}(\theta_{0}).
\end{equation}

The tangential region becomes:

\begin{equation}\label{eq:auto103}
T = \{\theta \in \Theta:g_{x}(\theta) > g_{x}(\theta_{0})\}.
\end{equation}

It groups together the parameter values that are more plausible than those \(\theta_{0}\) based on the posterior density.

The evidence against the one-off hypothesis is:

\begin{equation}\label{eq:auto104}
\bar{ev}(H_{0}) = \int_{T}^{}g_{x}(\theta)\,d\theta.
\end{equation}

The e-value is then:

\begin{equation}\label{eq:auto105}
EV(H_{0}) = 1 - \bar{ev}(H_{0}).
\end{equation}

A low value \(EV(H_{0})\) indicates that the point hypothesis is poorly supported by the data. A high value indicates that the data do not provide sufficient evidence against this hypothesis.

The FBST thus offers a consistent Bayesian procedure for testing a precise value of a parameter. It preserves the hypothesis in its exact form and bases the decision on the complete posterior density.

\textbf{Examples.}

In a meta-analysis, the parameter \(\theta\) can represent the overall effect estimated from several studies. For example, \(\theta\) it can refer to a standardized mean difference, a log-risk ratio, or a log-odds ratio.

After observing the data \(x\), we obtain a posterior density:

\begin{equation}\label{eq:auto106}
g_{x}(\theta) = g(\theta \mid x).
\end{equation}

This density is defined for all possible values of \(\theta\) in the parametric space \(\Theta\). For example, if \(\theta\) represents a continuous global effect, we can take:

\begin{equation}\label{eq:auto107}
\Theta = \mathbb{R.}
\end{equation}

This means that:

\begin{equation}\label{eq:auto108}
g_{x}(\theta)
\end{equation}

is defined for all real values of \(\theta\), as:

\begin{equation}\label{eq:auto109}
\theta = - 1,\theta = 0,\theta = 0.20,\theta = 0.50,\theta = 1.
\end{equation}

\textbf{Example 1: Point hypothesis}

Suppose we want to test whether the overall effect of the treatment is equal to a clinical reference value:

\begin{equation}\label{eq:auto110}
H_{0}:\theta = 0.20.
\end{equation}

The alternative hypothesis is:

\begin{equation}\label{eq:auto111}
H_{1}:\theta \neq 0.20.
\end{equation}

In this case, the space defined by the hypothesis is:

\begin{equation}\label{eq:auto112}
\Theta_{H} = \{ 0.20\}.
\end{equation}

The quantity used in the FBST is:

\begin{equation}\label{eq:auto113}
g^{*} = \underset{\theta \in \Theta_{H}}{\sup}g_{x}(\theta).
\end{equation}

Since \(\Theta_{H}\) it contains only one value, we directly obtain:

\begin{equation}\label{eq:auto114}
g^{*} = g_{x}(0.20).
\end{equation}

So, in this example, \(g^{*}\) is simply the value of the posterior density at the point \(\theta = 0.20\).

The tangential region is then:

\begin{equation}\label{eq:auto115}
T = \{\theta \in \Theta:g_{x}(\theta) > g_{x}(0.20)\}.
\end{equation}

This means that it contains all the \(T\) most plausible \(0.20\) values \(\theta\) according to the posterior density.

\textbf{Example 2: Interval hypothesis}

Let us now suppose that we wish to test whether the overall effect of the treatment falls within a clinically acceptable range:

\begin{equation}\label{eq:auto116}
H_{0}:0.20 < \theta < 0.50.
\end{equation}

The alternative hypothesis is:

\begin{equation}\label{eq:auto117}
H_{1}:\theta \leq 0.20\text{ou}\theta \geq 0.50.
\end{equation}

Here, the space defined by the hypothesis is:

\begin{equation}\label{eq:auto118}
\Theta_{H} = (0.20,0.50).
\end{equation}

This means that, under \(H_{0}\), \(\theta\) can take any value between \(0.20\) and \(0.50\), for example:

\begin{equation}\label{eq:auto119}
\theta = 0.25,\theta = 0.30,\theta = 0.40,\theta = 0.49.
\end{equation}

In this case, the quantity of FBST is:

\begin{equation}\label{eq:auto120}
g^{*} = \underset{\theta \in (0.20,0.50)}{\sup}g_{x}(\theta).
\end{equation}

In other words, we are looking for the largest value of the posterior density among all the values of \(\theta\) located between \(0.20\) and \(0.50\).

For example, if the posterior density is maximal in the interval at:

\begin{equation}\label{eq:auto121}
\theta = 0.35,
\end{equation}

SO :

\begin{equation}\label{eq:auto122}
g^{*} = g_{x}(0.35).
\end{equation}

But if the posterior density is maximal outside the interval, for example around:

\begin{equation}\label{eq:auto123}
\theta = 0.65,
\end{equation}

then the largest value of \(g_{x}(\theta)\) in the interval \(\left( 0.20,0.50 \right)\) will be reached near the upper bound:

\begin{equation}\label{eq:auto124}
\theta = 0.50.
\end{equation}

In this case, we write approximately:

\begin{equation}\label{eq:auto125}
g^{*} \approx g_{x}(0.50).
\end{equation}

The tangential region then becomes:

\begin{equation}\label{eq:auto126}
T = \{\theta \in \Theta:g_{x}(\theta) > g^{*}\}.
\end{equation}

It contains the values of \(\theta\) which are more plausible than the values belonging to the tested interval.

Thus, in example 2, \(g_{x}(\theta)\) is defined for all possible values of \(\theta\), but the calculation of \(g^{*}\) is only done on the interval:

\begin{equation}\label{eq:auto127}
0.20 < \theta < 0.50.
\end{equation}

SO :

\begin{equation}\label{eq:auto128}
g_{x}(\theta)\text{est~d}\text{éfinie}\text{~sur~}\Theta = \mathbb{R},
\end{equation}

but :

\begin{equation}\label{eq:auto129}
g^{*}\text{est~calculée~sur~}\Theta_{H} = (0.20,0.50).
\end{equation}

\section{Proposed Bayesian Method B-FBST}

In this work, we propose a bootstrapped Bayesian method, based on the Full Bayesian Significance Test (FBST), to assess the existence of a linear correlation between two quantitative variables. The objective is to test the null hypothesis of the absence of a linear correlation.

\begin{equation}\label{eq:auto130}
H_{0}:\rho = 0
\end{equation}

against the alternative bilateral hypothesis:

\begin{equation}\label{eq:auto131}
H_{1}:\rho \neq 0.
\end{equation}

Consider an observed sample composed of \(n\) pairs:

\begin{equation}\label{eq:auto132}
(x_{i},y_{i}),i = 1,\ldots,n.
\end{equation}

Pearson\textquotesingle s empirical correlation coefficient is first calculated by:

\begin{equation}\label{eq:auto133}
r = \frac{\sum_{i = 1}^{n}(x_{i} - \bar{x})(y_{i} - \bar{y})}{\sqrt{\sum_{i = 1}^{n}(x_{i} - \bar{x})^{2}\sum_{i = 1}^{n}(y_{i} - \bar{y})^{2}}}.
\end{equation}

To account for sampling instability, \(R\) bootstrap samples are then generated by resampling with replacement of the observed pairs \(\left( x_{i},y_{i} \right)\). For each bootstrap sample \(b = 1,\ldots,R\), a bootstrapped correlation coefficient, denoted:

\begin{equation}\label{eq:auto134}
r^{*(b)}.
\end{equation}

For each value \(r^{*(b)}\), the posterior distribution of the correlation coefficient \(\rho\) is defined on the interval \(( - 1,1)\) by:

\begin{equation}\label{eq:auto135}
{\pi}^{(b)}\left( \rho\mid r^{*(b)} \right) = \frac{\left( 1 - \rho^{2})^{\frac{n - 1}{2}}(1 - r^{*(b)}\rho \right)^{- \left( n-\frac{3}{2} \right)}}{\int_{- 1}^{1}{(1 -}u^{2})^{\frac{n - 1}{2}}(1 - r^{*(b)}u)^{- \left( n-\frac{3}{2} \right)}du}, - 1 < \rho < 1.
\end{equation}

This formulation is associated with a uniform a priori law on the space of correlations:

\begin{equation}\label{eq:auto136}
\pi(\rho) = \frac{1}{2}, - 1 < \rho < 1.
\end{equation}

To aggregate the information from the different bootstrap samples, a weighting inspired by Rubin\textquotesingle s Bayesian bootstrap is introduced. We consider a random vector with the following weight:

\begin{equation}\label{eq:auto137}
(w_{1},\ldots,w_{R}) \sim \text{Dirichlet}(1,\ldots,1),
\end{equation}

with :

\begin{equation}\label{eq:auto138}
w_{b} \geq 0,\sum_{b = 1}^{R}w_{b} = 1.
\end{equation}

The aggregate bootstrapped a posteriori density is then defined by:

\begin{equation}\label{eq:auto139}
\pi^{\left( \text{Rubin} \right)}\left( \rho\mid r \right) = \sum_{b = 1}^{R}w_{b}\,\pi^{(b)}\left( \rho\mid r^{*(b)} \right).
\end{equation}

This aggregate density forms the basis of the proposed B-FBST method.

To apply the FBST, we first evaluate the aggregated posterior density under the null hypothesis:

\begin{equation}\label{eq:auto140}
\pi_{0} = \pi^{\left( \text{Rubin} \right)}(0 \mid r).
\end{equation}

We then define the tangential region as the set of values of \(\rho\) whose a posteriori density is greater than that observed under the null hypothesis:

\begin{equation}\label{eq:auto141}
T = \left\{ \rho \in ( - 1,1):\pi^{\left( \text{Rubin} \right)}(\rho \mid r) > \pi^{\left( \text{Rubin} \right)}(0 \mid r) \right\}.
\end{equation}

The measure of evidence against the null hypothesis is then given by:

\begin{equation}\label{eq:auto142}
\bar{ev}\left( H_{0} \right) = \int_{T}^{}\pi^{\left( \text{Rubin} \right)}\left( \rho\mid r \right)\,d\rho.
\end{equation}

The e-value in favor of the null hypothesis is defined by:

\begin{equation}\label{eq:auto143}
EV(H_{0}) = 1 - \bar{ev}(H_{0}).
\end{equation}

Thus, a low value of \(EV(H_{0})\) indicates that the a posteriori mass is more concentrated in a region where the density is higher than under the assumption \(\rho = 0\). This translates into stronger evidence against the absence of linear correlation.

In this study, the decision rule used is as follows:

\begin{equation}\label{eq:auto144}
EV(H_{0}) < 0.20 \Longrightarrow \text{rejet~de~}H_{0}:\rho = 0.
\end{equation}

Conversely:

\begin{equation}\label{eq:auto145}
EV(H_{0}) \geq 0.20 \Longrightarrow \text{non-rejet~de~}H_{0}.
\end{equation}

The threshold \(0.20\) is used as a decision criterion to identify sufficient evidence against the null hypothesis. The \(EV(H_{0})\) lower the value, the stronger the evidence against the absence of linear correlation.

The following table presents an interpretation grid for the e-value used in this study.

\begin{table}[H]
\centering
\small
\setlength{\tabcolsep}{3pt}
\renewcommand{\arraystretch}{1.18}
\caption{E-value interpretation grid.}\label{tab:evalue}
\begin{tabular}{@{}
  >{\raggedright\arraybackslash}p{(\columnwidth - 4\tabcolsep) * \real{0.2740}}
  >{\raggedright\arraybackslash}p{(\columnwidth - 4\tabcolsep) * \real{0.3324}}
  >{\raggedright\arraybackslash}p{(\columnwidth - 4\tabcolsep) * \real{0.3936}}@{}}
\toprule
\begin{minipage}[b]{\linewidth}\raggedright
Value of \(\mathbf{EV(}\mathbf{H}_{\mathbf{0}}\mathbf{)}\)
\end{minipage} & \begin{minipage}[b]{\linewidth}\raggedright
Statistical interpretation
\end{minipage} & \begin{minipage}[b]{\linewidth}\raggedright
Decision
\end{minipage} \\
\midrule

\(\mathbf{EV(}\mathbf{H}_{\mathbf{0}}\mathbf{) < 0.05}\) & Very strong evidence against \(H_{0}\) & Strong rejection of \(H_{0}\) \\
\(\mathbf{0.05 \leq EV(}\mathbf{H}_{\mathbf{0}}\mathbf{) < 0.10}\) & Strong evidence against \(H_{0}\) & Rejection of \(H_{0}\) \\
\(\mathbf{0.10 \leq EV(}\mathbf{H}_{\mathbf{0}}\mathbf{) < 0.20}\) & Moderate evidence against \(H_{0}\) & Rejection according to the rule adopted \\
\(\mathbf{0.20 \leq EV(}\mathbf{H}_{\mathbf{0}}\mathbf{) < 0.50}\) & Weak evidence against \(H_{0}\) & Cautious non-rejection \\
\(\mathbf{EV(}\mathbf{H}_{\mathbf{0}}\mathbf{) \geq 0.50}\) & Relative support for \(H_{0}\) & Non-rejection of \(H_{0}\) \\
\bottomrule
\end{tabular}
\end{table}

This approach allows combining Bayesian information derived from the marginal likelihood with \(\rho\) the sampling uncertainty represented by the bootstrap. The proposed B-FBST method thus provides a measure of evidence against the hypothesis of no correlation, while taking into account the variability of the observed data.

\section{Simulation plan used}

To evaluate the performance of the B-FBST method in correlation testing, a Monte Carlo simulation study was conducted. The main objective was to compare the proposed method with two reference approaches: the classical Pearson test and the Pearson bootstrap test.

The three methods being compared are therefore:

\begin{equation}\label{eq:auto146}
\text{B-FBST~},\ \text{Pearson~classique},\ \text{Pearson~bootstrap}.
\end{equation}

For each simulated scenario, we generate:

\begin{equation}\label{eq:auto147}
MC = 500
\end{equation}

independent samples of size \(n\). For each sample, the three methods are applied, then the average percentage of correct decisions is calculated.

The test in question is as follows:

\begin{equation}\label{eq:auto148}
H_{0}:\rho = 0
\end{equation}

against the alternative bilateral hypothesis:

\begin{equation}\label{eq:auto149}
H_{1}:\rho \neq 0.
\end{equation}

A decision is considered correct in the following two cases:

\begin{equation}\label{eq:auto150}
\rho = 0 \Longrightarrow \text{non-rejet~de~}H_{0},
\end{equation}

And :

\begin{equation}\label{eq:auto151}
\rho \neq 0 \Longrightarrow \text{rejet~de~}H_{0}.
\end{equation}

The number of bootstrap replications is set to:

\begin{equation}\label{eq:auto152}
R = 200.
\end{equation}

For the Rubin B-FBST method, the decision rule used is:

\begin{equation}\label{eq:auto153}
EV(H_{0}) < 0.20 \Longrightarrow \text{rejet~de~}H_{0}.
\end{equation}

Conversely:

\begin{equation}\label{eq:auto154}
EV(H_{0}) \geq 0.20 \Longrightarrow \text{non-rejet~de~}H_{0}.
\end{equation}

In order to study the behavior of the methods in different statistical situations, ten scenarios are considered. These scenarios cover the classical normal case, thick-tailed distributions, contamination by extreme values, skewness, non-linearity, weak correlations, small samples, heteroscedasticity, heterogeneity of groups and negative correlation.

The first scenario, denoted \(S1\), corresponds to the bivariate normal model. The observations are generated according to:

\begin{equation}\label{eq:auto155}
\left( \begin{array}{r}
X_{i} \\
Y_{i}
\end{array} \right) \sim \mathcal{N}_{2}\left\lbrack \left( \begin{array}{r}
0 \\
0
\end{array} \right),\begin{pmatrix}
1 & \rho \\
\rho & 1
\end{pmatrix} \right\rbrack.
\end{equation}

This scenario constitutes the reference case, as it directly corresponds to the classic assumptions of the Pearson correlation test.

The second scenario, denoted \(S2\), is based on a multivariate Student\textquotesingle s t-distribution. First, we generate:

\begin{equation}\label{eq:auto156}
Z_{i} \sim \mathcal{N}_{2}(0,\Sigma_{\rho}),
\end{equation}

Then we define:

\begin{equation}\label{eq:auto157}
T_{i} = \frac{Z_{i}}{\sqrt{U_{i}/\nu}},U_{i} \sim \chi_{\nu}^{2}.
\end{equation}

In this simulation, the number of degrees of freedom is fixed at:

\begin{equation}\label{eq:auto158}
\nu = 3.
\end{equation}

This scenario allows us to study the effect of thick tails on the performance of test methods.

The third scenario, noted as \(S3\), introduces contamination by extreme values. The observations come from the following mixture:

\begin{equation}\label{eq:auto159}
(X_{i},Y_{i}) \sim (1 - \varepsilon)\mathcal{N}_{2}(0,\Sigma_{\rho}) + \varepsilon\mathcal{N}_{2}(\mu_{o},\Sigma_{o}).
\end{equation}

In the simulation, we fix:

\begin{equation}\label{eq:auto160}
\varepsilon = 0.10,\mu_{o} = \left( \begin{array}{r}
5 \\
5
\end{array} \right),\Sigma_{o} = 4I_{2}.
\end{equation}

This scenario allows us to evaluate the robustness of the methods in the presence of atypical observations.

The fourth scenario, denoted \(S4\), considers log-normal data. First, we generate:

\begin{equation}\label{eq:auto161}
(U_{i},V_{i}) \sim \mathcal{N}_{2}(0,\Sigma_{\rho}),
\end{equation}

Then we ask:

\begin{equation}\label{eq:auto162}
X_{i} = \exp(U_{i}),Y_{i} = \exp(V_{i}).
\end{equation}

This scenario introduces a strong asymmetry in the marginal distributions.

The fifth scenario, denoted \(S5\), corresponds to a non-linear relationship. The data is generated according to:

\begin{equation}\label{eq:auto163}
X_{i}\mathcal{\sim N}(0,1),
\end{equation}

And :

\begin{equation}\label{eq:auto164}
Y_{i} = X_{i}^{2} + \varepsilon_{i},\varepsilon_{i}\mathcal{\sim N}(0,1).
\end{equation}

This scenario allows us to study the behavior of methods when there is a relationship between \(X\) and \(Y\), but that this relationship is not necessarily linear.

The sixth scenario, denoted \(S6\), studies the case of a large sample size with a low correlation. The observations follow the bivariate normal model:

\begin{equation}\label{eq:auto165}
(X_{i},Y_{i}) \sim \mathcal{N}_{2}(0,\Sigma_{\rho}),
\end{equation}

with :

\begin{equation}\label{eq:auto166}
\rho = 0.10,n = 200.
\end{equation}

This scenario allows us to examine the ability of the methods to detect a weak correlation as the sample size increases.

The seventh scenario, noted as \(S7\), concerns the case of a small sample. The data is generated according to:

\begin{equation}\label{eq:auto167}
(X_{i},Y_{i}) \sim \mathcal{N}_{2}(0,\Sigma_{\rho}),
\end{equation}

with :

\begin{equation}\label{eq:auto168}
n = 10,\rho = 0.50.
\end{equation}

This scenario allows us to assess the stability of the methods when the available information is limited.

The eighth scenario, denoted \(S8\), introduces a heteroscedastic structure. First, we generate:

\begin{equation}\label{eq:auto169}
X_{i}\mathcal{\sim N}(0,1),
\end{equation}

Then :

\begin{equation}\label{eq:auto170}
Y_{i} = \rho X_{i} + \sqrt{1 + X_{i}^{2}}\,\varepsilon_{i},\varepsilon_{i}\mathcal{\sim N}(0,1).
\end{equation}

Thus, the conditional variance of \(Y_{i}\) knowing \(X_{i}\) is given by:

\begin{equation}\label{eq:auto171}
Var(Y_{i} \mid X_{i}) = 1 + X_{i}^{2}.
\end{equation}

This scenario allows us to study the impact of a non-constant conditional variance.

The ninth scenario, denoted \(S9\), corresponds to a mixture of groups. A group variable is generated:

\begin{equation}\label{eq:auto172}
G_{i} \sim \text{Bernoulli}(0.30).
\end{equation}

If :

\begin{equation}\label{eq:auto173}
G_{i} = 0,
\end{equation}

SO :

\begin{equation}\label{eq:auto174}
(X_{i},Y_{i}) \sim \mathcal{N}_{2}(\mu_{1},\Sigma_{\rho_{1}}),\rho_{1} = 0.20.
\end{equation}

If :

\begin{equation}\label{eq:auto175}
G_{i} = 1,
\end{equation}

SO :

\begin{equation}\label{eq:auto176}
(X_{i},Y_{i}) \sim \mathcal{N}_{2}(\mu_{2},\Sigma_{\rho_{2}}),\rho_{2} = 0.80.
\end{equation}

In the simulation, we fix:

\begin{equation}\label{eq:auto177}
\mu_{1} = \left( \begin{array}{r}
0 \\
0
\end{array} \right),\mu_{2} = \left( \begin{array}{r}
2 \\
2
\end{array} \right).
\end{equation}

This scenario allows us to evaluate the methods in the presence of structural heterogeneity between groups.

The tenth scenario, denoted \(S10\), corresponds to a negative correlation. The data is generated according to:

\begin{equation}\label{eq:auto178}
(X_{i},Y_{i}) \sim \mathcal{N}_{2}(0,\Sigma_{\rho}),
\end{equation}

with :

\begin{equation}\label{eq:auto179}
\rho = - 0.50.
\end{equation}

This scenario verifies the ability of the methods to detect an inverse linear association.

The following table summarizes the simulation plan used.

\begin{table}[H]
\centering
\small
\setlength{\tabcolsep}{3pt}
\renewcommand{\arraystretch}{1.18}
\caption{Simulation scenarios}\label{tab:scenarios}
\begin{tabular}{@{}
  >{\raggedright\arraybackslash}p{(\columnwidth - 8\tabcolsep) * \real{0.1374}}
  >{\raggedright\arraybackslash}p{(\columnwidth - 8\tabcolsep) * \real{0.2831}}
  >{\raggedright\arraybackslash}p{(\columnwidth - 8\tabcolsep) * \real{0.0747}}
  >{\raggedright\arraybackslash}p{(\columnwidth - 8\tabcolsep) * \real{0.1318}}
  >{\raggedright\arraybackslash}p{(\columnwidth - 8\tabcolsep) * \real{0.3730}}@{}}
\toprule
\begin{minipage}[b]{\linewidth}\raggedright
Scenario
\end{minipage} & \begin{minipage}[b]{\linewidth}\raggedright
Distribution
\end{minipage} & \begin{minipage}[b]{\linewidth}\raggedright
\(\mathbf{n}\)
\end{minipage} & \begin{minipage}[b]{\linewidth}\raggedright
\(\boldsymbol{\rho}\)
\end{minipage} & \begin{minipage}[b]{\linewidth}\raggedright
Objective
\end{minipage} \\
\midrule

\(\mathbf{S}\mathbf{1}\) & Normal & 30 & 0.50 & Reference case \\
\(\mathbf{S}\mathbf{2}\) & Student & 30 & 0.50 & Thick tails \\
\(\mathbf{S}\mathbf{3}\) & Contamination & 30 & 0.50 & Extreme values \\
\(\mathbf{S}\mathbf{4}\) & Log-normal & 50 & 0.50 & Asymmetry \\
\(\mathbf{S}\mathbf{5}\) & Non-linear & 50 & 0 & Non-linear relationship \\
\(\mathbf{S}\mathbf{6}\) & Tall \(n\), weak \(\rho\) & 200 & 0.10 & Weak correlation \\
\(\mathbf{S}\mathbf{7}\) & Small sample & 10 & 0.50 & Robustness in small sample \\
\(\mathbf{S}\mathbf{8}\) & Heteroscedasticity & 50 & 0.50 & Non-constant variance \\
\(\mathbf{S}\mathbf{9}\) & Mix of groups & 100 & Variable & Heterogeneity \\
\(\mathbf{S}\mathbf{10}\) & Negative correlation & 50 & -0.50 & inverse association \\
\bottomrule
\end{tabular}
\end{table}

Thus, this simulation plan allows the methods to be evaluated under various conditions. It covers both situations favorable to the Pearson test, such as the bivariate normal model, and more complex situations, such as non-normality, asymmetry, contamination by extreme values, non-linearity, weak correlations, small samples, heteroscedasticity and heterogeneity of groups.

\section{Results of the comparative simulation}

This section presents the results of a Monte Carlo simulation study conducted to evaluate the performance of the proposed Bayesian method \textbf{B-FBST} for linear correlation testing. The results of this method are compared to those of the classical Pearson test and the Pearson bootstrap test.

For each scenario, \(MC = 500\) independent samples were generated. The number of bootstrap replications is fixed \(R = 200\). Performance is expressed as the average percentage of correct decisions. For the \textbf{B-FBST method} , the decision rule used is:

\begin{equation}\label{eq:auto182}
EV(H_{0}) < 0.20 \Longrightarrow \text{rejet~de~}H_{0}:\rho = 0.
\end{equation}

For the classic Pearson test, the decision is based on the p-value:

\begin{equation}\label{eq:auto183}
p\text{-value} < 0.05 \Longrightarrow \text{rejet~de~}H_{0}.
\end{equation}

For the Pearson bootstrap test, the decision is based on the 95\% bootstrap confidence interval of the correlation coefficient:

\begin{equation}\label{eq:auto184}
0 \notin IC_{95\%}(r^{*}) \Longrightarrow \text{rejet~de~}H_{0}.
\end{equation}

The results obtained are presented in Table (3) and Figure (1).

\begin{table}[H]
\centering
\small
\setlength{\tabcolsep}{3pt}
\renewcommand{\arraystretch}{1.18}
\caption{Comparative performance of methods according to simulated scenarios}\label{tab:performance}
\begin{tabular}{@{}
  >{\raggedright\arraybackslash}p{(\columnwidth - 12\tabcolsep) * \real{0.1265}}
  >{\raggedright\arraybackslash}p{(\columnwidth - 12\tabcolsep) * \real{0.2487}}
  >{\raggedright\arraybackslash}p{(\columnwidth - 12\tabcolsep) * \real{0.0656}}
  >{\raggedright\arraybackslash}p{(\columnwidth - 12\tabcolsep) * \real{0.0816}}
  >{\raggedright\arraybackslash}p{(\columnwidth - 12\tabcolsep) * \real{0.1205}}
  >{\raggedright\arraybackslash}p{(\columnwidth - 12\tabcolsep) * \real{0.1189}}
  >{\raggedright\arraybackslash}p{(\columnwidth - 12\tabcolsep) * \real{0.2382}}@{}}
\toprule
\begin{minipage}[b]{\linewidth}\raggedright
Scenario
\end{minipage} & \begin{minipage}[b]{\linewidth}\raggedright
Distribution
\end{minipage} & \begin{minipage}[b]{\linewidth}\raggedright
\(\mathbf{n}\)
\end{minipage} & \begin{minipage}[b]{\linewidth}\raggedright
\(\boldsymbol{\rho}\)
\end{minipage} & \begin{minipage}[b]{\linewidth}\raggedright
B-FBST
\end{minipage} & \begin{minipage}[b]{\linewidth}\raggedright
Pearson
\end{minipage} & \begin{minipage}[b]{\linewidth}\raggedright
Pearson bootstrap
\end{minipage} \\
\midrule

S1 & Normal & 30 & 0.50 & 92.0 & 86.6 & 87.4 \\
S2 & Student & 30 & 0.50 & 81.6 & 77.8 & 70.6 \\
S3 & Contamination & 30 & 0.50 & 99.2 & 99.2 & 95.2 \\
S4 & Log-normal & 50 & 0.50 & 84.4 & 76.4 & 84.6 \\
S5 & Non-linear & 50 & 0.00 & 75.6 & 72.0 & 90.4 \\
S6 & Tall \(n\), weak \(\rho\) & 200 & 0.10 & 35.0 & 28.6 & 29.2 \\
S7 & Small sample & 10 & 0.50 & 55.8 & 30.0 & 37.8 \\
S8 & Heteroscedasticity & 50 & 0.50 & 68.0 & 65.4 & 52.8 \\
S9 & Mix of groups & 100 & 0.50 & 100.0 & 100.0 & 100.0 \\
S10 & Negative correlation & 50 & -0.50 & 98.2 & 95.4 & 96.0 \\
\bottomrule
\end{tabular}
\end{table}

\begin{figure}[htbp]
\centering
\includegraphics[width=0.92\textwidth,height=0.52\textheight,keepaspectratio]{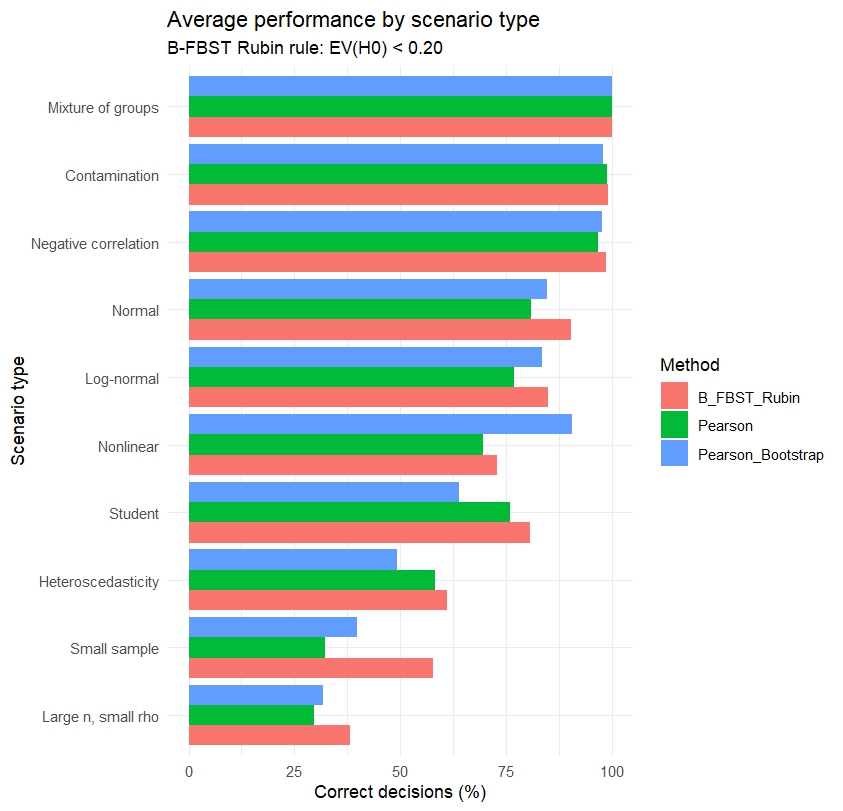}
\caption{Comparative performance of correlation testing methods according to simulated scenarios}
\end{figure}

The results show that the \textbf{B-FBST method} exhibits generally favorable performance. It is superior to or comparable to the classical Pearson test in most scenarios. In the reference normal scenario \(S1\), the B-FBST method achieves 92\% correct decisions, compared to 86.6\% for Pearson and 87.4\% for Pearson bootstrap. This result indicates that the proposed method offers good detection capabilities when the assumptions of the bivariate normal model are met.

In the scenario \(S2\) based on a thick-tailed Student\textquotesingle s t-distribution, the B-FBST method achieves 81.6\% correct decisions. This surpasses both the classical Pearson test, which achieves 77.8\%, and the bootstrap Pearson test, which achieves 70.6\%. This result suggests that the proposed method maintains good robustness even with distributions exhibiting thick tails.

In the scenario \(S3\) characterized by contamination from extreme values, both B-FBST and classical Pearson achieve 99.2\% correct decisions. The bootstrap Pearson test achieves 95.2\%. These high values indicate that the simulated association is strongly detected despite the presence of outliers.

In the scenario \(S4\) corresponding to log-normal data, B-FBST achieves 84.4\% correct decisions. This performance is very close to that of the bootstrap Pearson test, which reaches 84.6\%, and higher than that of the classical Pearson test, which reaches 76.4\%. This result demonstrates the value of the bootstrapped approach in a context of skewed marginal distributions.

The scenario \(S5\) represents a non-linear relationship of the form:

\begin{equation}\label{eq:auto187}
Y = X^{2} + \varepsilon.
\end{equation}

In this case, the theoretical linear correlation is considered to be zero. Therefore, the correct decision is not to reject the null hypothesis \(H_{0}:\rho = 0\). The Pearson bootstrap test performs best, with 90.4\% correct results. The B-FBST method achieves 75.6\%, while the classical Pearson test reaches 72\%. This result shows that B-FBST remains more sensitive in this nonlinear context, whereas the Pearson bootstrap test appears more conservative.

In the scenario \(S6\) corresponding to a low correlation \(\rho = 0.10\) with a large sample size \(n = 200\), all three methods exhibit reduced performance. However, B-FBST remains the best with 35\% correct decisions, compared to 28.6\% for Pearson and 29.2\% for Pearson bootstrap. This result confirms that detecting a very weak correlation remains difficult, even with a relatively large sample size.

In the scenario \(S7\) involving small samples, B-FBST achieves 55.8\% correct decisions. This performance is significantly higher than that of the classical Pearson test, which reaches 30\%, and that of the bootstrapped Pearson test, which reaches 37.8\%. This result is important because it suggests that the bootstrapped Bayesian method makes better use of available information when the sample size is small.

In this scenario \(S8\), with heteroscedasticity present, B-FBST achieves 68\% correct decisions, compared to 65.4\% for classical Pearson and 52.8\% for Pearson bootstrap. The proposed method therefore retains a slight advantage in a context of non-constant conditional variance.

Finally, in scenarios \(S9\) A and B \(S10\), performance is very high. In the mixed-groups scenario \(S9\), all three methods achieve 100\% correct decisions. In the negative correlation scenario \(S10\), B-FBST achieves 98.2\%, compared to 95.4\% for classical Pearson and 96\% for Pearson bootstrap. These results show that all three approaches effectively detect strong associations, whether positive or negative.

Table 4 presents the mean values of the e-value associated with the B-FBST method and the p-value associated with the classical Pearson test.

\begin{table}[H]
\centering
\small
\setlength{\tabcolsep}{3pt}
\renewcommand{\arraystretch}{1.18}
\caption{Mean values of the e-value and the p-value.}\label{tab:meanvalues}
\begin{tabular}{@{}
  >{\raggedright\arraybackslash}p{(\columnwidth - 6\tabcolsep) * \real{0.1638}}
  >{\raggedright\arraybackslash}p{(\columnwidth - 6\tabcolsep) * \real{0.3218}}
  >{\raggedright\arraybackslash}p{(\columnwidth - 6\tabcolsep) * \real{0.2751}}
  >{\raggedright\arraybackslash}p{(\columnwidth - 6\tabcolsep) * \real{0.2394}}@{}}
\toprule
\begin{minipage}[b]{\linewidth}\raggedright
Scenario
\end{minipage} & \begin{minipage}[b]{\linewidth}\raggedright
Distribution
\end{minipage} & \begin{minipage}[b]{\linewidth}\raggedright
Average \(\mathbf{EV(}\mathbf{H}_{\mathbf{0}}\mathbf{)}\)
\end{minipage} & \begin{minipage}[b]{\linewidth}\raggedright
Mean p-value
\end{minipage} \\
\midrule

S1 & Normal & 0.0649 & 0.0370 \\
S2 & Student & 0.1223 & 0.0762 \\
S3 & Contamination & 0.0115 & 0.0039 \\
S4 & Log-normal & 0.0997 & 0.0644 \\
S5 & Non-linear & 0.4497 & 0.3033 \\
S6 & Tall \(n\), weak \(\rho\) & 0.3672 & 0.2601 \\
S7 & Small sample & 0.2706 & 0.2506 \\
S8 & Heteroscedasticity & 0.2005 & 0.1237 \\
S9 & Mix of groups & 0.000006 & 0.000000003 \\
S10 & Negative correlation & 0.0240 & 0.0081 \\
\bottomrule
\end{tabular}
\end{table}

The average values \(EV(H_{0})\) confirm the interpretation of the FBST test: the lower the e-value, the stronger the evidence against the null hypothesis. In scenarios \(S3\), , \(S9\) and \(S10\), the average e-values are particularly low, at 0.0115, 0.000006, and 0.0240, respectively. These results reflect strong evidence against the hypothesis of no linear correlation.

Conversely, scenarios \(S5\) and exhibit higher average e-values. This indicates weaker or more unstable evidence against the null hypothesis. This result is consistent with the nature of these scenarios: a nonlinear relationship without \(S6\) a \(S7\) clear linear correlation, weak correlation, or limited statistical information due to a small sample size.

Overall, the results show that the B-FBST method is an interesting Bayesian alternative to the classical Pearson test. It is particularly advantageous in situations where information is limited or unstable, notably in the presence of small samples, thick tails, skewness, or heteroscedasticity. However, its interpretation must remain cautious in cases of nonlinear relationships or very weak correlations. In these situations, detecting a linear association remains difficult, regardless of the method used.

\section{Conclusion}

In this article, we propose a bootstrapped Bayesian approach, called B-FBST, to test for the existence of a linear correlation between two quantitative variables. This method relies on the marginal likelihood of the correlation coefficient \(\rho\), combined with a bootstrap procedure to account for sampling instability. The evidence against the null hypothesis \(H_{0}:\rho = 0\) is then evaluated using the Full Bayesian Significance Test via the e-value.

The results of the Monte Carlo simulation study show that the B-FBST method exhibits generally favorable performance compared to the classical Pearson test and the Pearson bootstrap test. It yields particularly interesting results in several situations, notably when the data follow a bivariate normal distribution, when they exhibit thick tails, skewness, contamination by extreme values, heteroscedasticity, or when the sample size is small.

One of the most important results concerns the case of small samples. In this context, the B-FBST method performs better than the two comparison methods. This suggests that the bootstrapped Bayesian approach makes better use of available information when data is limited. Similarly, in scenarios of negative correlation or group mixing, the proposed method maintains very good detection capabilities.

However, the simulations also reveal some limitations. In the case of a nonlinear relationship, the Pearson bootstrap test appears more conservative and yields a higher success rate. Furthermore, when the correlation is very weak, even with a large sample size, all three methods exhibit reduced performance. This confirms that detecting a weak linear association remains a challenging statistical problem.

Thus, the B-FBST method can be considered an interesting Bayesian alternative to Pearson\textquotesingle s correlation test. It allows not only testing the hypothesis of no correlation, but also quantifying the degree of evidence against this hypothesis through the e-value. Its use is particularly relevant when one wishes to incorporate sampling uncertainty and obtain a Bayesian measure of statistical evidence.

Future work could extend this study by examining the method\textquotesingle s sensitivity to the choice of decision threshold, the number of bootstrap replications, and other prior distributions \(\rho\). It would also be interesting to extend this approach to other measures of association, including Spearman\textquotesingle s rank correlation, Kendall\textquotesingle s rank correlation, or measures suited to nonlinear relationships.

\section*{References}
\addcontentsline{toc}{section}{References}

\begingroup\color{ReferenceBlue}
\begin{itemize}
\item
  Efron, B. (1992). Bootstrap methods : another look at the jackknife . In Breakthroughs in statistics : Methodology and distribution (pp. 569-593). New York, NY: Springer New York.
\item
  Fisher, R.A. (1915). Frequency distribution of the values of the correlation coefficient in samples from an indefinitely large population. Biometrika , 10(4), 507-521.
\item
  Lassance , RFL, Stern, JM, \& Stern, RB (2025). Nonparametric FBST for validating linear models . Physical Sciences Forum, 12(1), 2. https://doi.org/10.3390/psf2025012002
\item
  Pearson, K. (1895). VII. Note on regression and inheritance in the case of two parents. proceedings of the royal society of London, 58(347-352), 240-242.
\item
  Pereira, CADB (2025). Full Bayesian significant test (FBST). In International Encyclopedia of Statistical Science (pp. 996-1000). Berlin, Heidelberg: Springer Berlin Heidelberg.
\item
  Pereira, CA de B. (nd). Full Bayesian Significant Test -- FBST. Instituto de Matemática e Estatística , Universidade de São Paulo.
\item
  Pereira, CA de B., \& Stern, J.M. (1999). Evidence and credibility : Full Bayesian significance test for precise hypotheses . Entropy , 1(4), 99--110. https://www.mdpi.com/1099-4300/1/4/99
\item
  Pereira, CA de B., Stern, J.M., \& Wechsler, S. (2008). Can a significance test be truly Bayesian? Bayesian Analysis, 3(1), 79--100.
\item
  Rubin, D.B. (1981). The Bayesian bootstrap. The annals of statistics , 130-134.
\end{itemize}
\endgroup

\appendix
\section{Appendices}

\subsection{Demonstration of the Pearson correlation test statistic}

We consider a sample of \(n\) pairs of observations:

\begin{equation}\label{eq:auto188}
(x_{i},y_{i}),i = 1,\ldots,n.
\end{equation}

The following centered quantities are defined:

\begin{equation}\label{eq:auto189}
{S_{xx} = \sum_{i = 1}^{n}(x_{i} - \bar{x})^{2},
}{S_{yy} = \sum_{i = 1}^{n}(y_{i} - \bar{y})^{2},
}{S_{xy} = \sum_{i = 1}^{n}(x_{i} - \bar{x})(y_{i} - \bar{y}).}
\end{equation}

Pearson\textquotesingle s empirical correlation coefficient is then given by:

\begin{equation}\label{eq:auto190}
r = \frac{S_{xy}}{\sqrt{S_{xx}S_{yy}}}.
\end{equation}

To establish the test statistic, we use the relationship between Pearson\textquotesingle s correlation test and simple linear regression. We consider the following model:

\begin{equation}\label{eq:auto191}
Y_{i} = \beta_{0} + \beta_{1}X_{i} + \varepsilon_{i}.
\end{equation}

Testing for the absence of a linear correlation between \(X\) and \(Y\) is equivalent to testing:

\begin{equation}\label{eq:auto192}
H_{0}:\rho = 0.
\end{equation}

In the context of simple linear regression, this hypothesis is equivalent to the zero-slope test:

\begin{equation}\label{eq:auto193}
H_{0}:\beta_{1} = 0.
\end{equation}

The least squares estimator of the slope is:

\begin{equation}\label{eq:auto194}
{\widehat{\beta}}_{1} = \frac{S_{xy}}{S_{xx}}.
\end{equation}

The Student\textquotesingle s t-statistic associated with the slope test is defined by:

\begin{equation}\label{eq:auto195}
t_{obs} = \frac{{\widehat{\beta}}_{1}}{SE({\widehat{\beta}}_{1})}.
\end{equation}

However, the standard error of \({\widehat{\beta}}_{1}\) is given by:

\begin{equation}\label{eq:auto196}
SE({\widehat{\beta}}_{1}) = \sqrt{\frac{s^{2}}{S_{xx}}},
\end{equation}

Or :

\begin{equation}\label{eq:auto197}
s^{2} = \frac{SSE}{n - 2}.
\end{equation}

Here, \(SSE\) represents the sum of squared residuals. In a simple linear regression, we have:

\begin{equation}\label{eq:auto198}
SSE = S_{yy} - \frac{S_{xy}^{2}}{S_{xx}}.
\end{equation}

From the definition of Pearson\textquotesingle s correlation coefficient, we have:

\begin{equation}\label{eq:auto199}
r^{2} = \frac{S_{xy}^{2}}{S_{xx}S_{yy}}.
\end{equation}

SO :

\begin{equation}\label{eq:auto200}
S_{xy}^{2} = r^{2}S_{xx}S_{yy}.
\end{equation}

Dividing by \(S_{xx}\), we obtain:

\begin{equation}\label{eq:auto201}
\frac{S_{xy}^{2}}{S_{xx}} = r^{2}S_{yy}.
\end{equation}

Thus, the sum of the squared residuals becomes:

\begin{equation}\label{eq:auto202}
SSE = S_{yy} - r^{2}S_{yy}.
\end{equation}

SO :

\begin{equation}\label{eq:auto203}
SSE = S_{yy}(1 - r^{2}).
\end{equation}

We now substitute the following into the Student\textquotesingle s t-statistic:

\begin{equation}\label{eq:auto204}
t_{obs} = \frac{{\widehat{\beta}}_{1}}{SE({\widehat{\beta}}_{1})} = \frac{\frac{S_{xy}}{S_{xx}}}{\sqrt{\frac{SSE}{(n - 2)S_{xx}}}}.
\end{equation}

We can then write:

\begin{equation}\label{eq:auto205}
t_{obs} = \frac{S_{xy}}{S_{xx}}\sqrt{\frac{(n - 2)S_{xx}}{SSE}}.
\end{equation}

After simplification, we obtain:

\begin{equation}\label{eq:auto206}
t_{obs} = \frac{S_{xy}\sqrt{n - 2}}{\sqrt{S_{xx}SSE}}.
\end{equation}

As :

\begin{equation}\label{eq:auto207}
SSE = S_{yy}(1 - r^{2}),
\end{equation}

SO :

\begin{equation}\label{eq:auto208}
t_{obs} = \frac{S_{xy}\sqrt{n - 2}}{\sqrt{S_{xx}S_{yy}(1 - r^{2})}}.
\end{equation}

Gold :

\begin{equation}\label{eq:auto209}
r = \frac{S_{xy}}{\sqrt{S_{xx}S_{yy}}}.
\end{equation}

Therefore :

\begin{equation}\label{eq:auto210}
t_{obs} = r\sqrt{\frac{n - 2}{1 - r^{2}}}.
\end{equation}

Thus, the Pearson correlation test statistic is:

\begin{equation}\label{eq:auto211}
t_{obs} = r\sqrt{\frac{n - 2}{1 - r^{2}}}
\end{equation}

Under the null hypothesis:

\begin{equation}\label{eq:auto212}
H_{0}:\rho = 0,
\end{equation}

and under the assumptions of bivariate normality and independence of observations, this statistic follows a Student\textquotesingle s t-distribution with \(n - 2\) degrees of freedom:

\begin{equation}\label{eq:auto213}
t_{obs} \sim t_{n - 2}.
\end{equation}

\subsection{Demonstration that \texorpdfstring{$t_{obs}\sim t_{n-2}$}{t\_obs follows t\_(n-2)}}

We consider the simple linear regression model:

\begin{equation}\label{eq:auto214}
Y_{i} = \beta_{0} + \beta_{1}X_{i} + \varepsilon_{i},
\end{equation}

where the errors are assumed to be independent and normally distributed:

\begin{equation}\label{eq:auto215}
\varepsilon_{i}\mathcal{\sim N}(0,\sigma^{2}).
\end{equation}

In this context, testing for the absence of linear correlation between \(X\) and \(Y\) is equivalent to testing:

\begin{equation}\label{eq:auto216}
H_{0}:\rho = 0.
\end{equation}

This hypothesis is equivalent, in the simple linear regression model, to the zero-slope test:

\begin{equation}\label{eq:auto217}
H_{0}:\beta_{1} = 0.
\end{equation}

The least squares estimator of the slope is given by:

\begin{equation}\label{eq:auto218}
{\widehat{\beta}}_{1} = \frac{S_{xy}}{S_{xx}}.
\end{equation}

Under the assumptions of the linear normal model, this estimator follows a normal distribution:

\begin{equation}\label{eq:auto219}
{\widehat{\beta}}_{1}\mathcal{\sim N}\left( \beta_{1},\frac{\sigma^{2}}{S_{xx}} \right).
\end{equation}

Under the null hypothesis \(H_{0}:\beta_{1} = 0\), we therefore obtain:

\begin{equation}\label{eq:auto220}
{\widehat{\beta}}_{1}\mathcal{\sim N}\left( 0,\frac{\sigma^{2}}{S_{xx}} \right).
\end{equation}

Therefore, the following standardized quantity follows a standard normal distribution:

\begin{equation}\label{eq:auto221}
Z = \frac{{\widehat{\beta}}_{1}}{\sigma/\sqrt{S_{xx}}}\mathcal{\sim N}(0,1).
\end{equation}

However, the variance \(\sigma^{2}\) is unknown. It is estimated by the residual variance:

\begin{equation}\label{eq:auto222}
s^{2} = \frac{SSE}{n - 2},
\end{equation}

where \(SSE\) denotes the sum of the squared residuals. In the normal linear model, we have:

\begin{equation}\label{eq:auto223}
\frac{SSE}{\sigma^{2}} \sim \chi_{n - 2}^{2}.
\end{equation}

Since \(SSE = (n - 2)s^{2}\), we obtain:

\begin{equation}\label{eq:auto224}
\frac{(n - 2)s^{2}}{\sigma^{2}} \sim \chi_{n - 2}^{2}.
\end{equation}

Thus, under \(H_{0}\), we have the following two results:

\begin{equation}\label{eq:auto225}
Z = \frac{{\widehat{\beta}}_{1}}{\sigma/\sqrt{S_{xx}}}\mathcal{\sim N}(0,1),
\end{equation}

And :

\begin{equation}\label{eq:auto226}
U = \frac{(n - 2)s^{2}}{\sigma^{2}} \sim \chi_{n - 2}^{2}.
\end{equation}

Furthermore, in the normal linear model, \(Z\) and \(U\) are independent. By definition of the Student\textquotesingle s t-distribution, if:

\begin{equation}\label{eq:auto227}
Z \sim \mathcal{N}(0,1),
\end{equation}

And :

\begin{equation}\label{eq:auto228}
U \sim \chi_{\nu}^{2},
\end{equation}

with \(Z\) and \(U\) independent, then:

\begin{equation}\label{eq:auto229}
\frac{Z}{\sqrt{U/\nu}} \sim t_{\nu}.
\end{equation}

Here, \(\nu = n - 2\). So:

\begin{equation}\label{eq:auto230}
\frac{\frac{{\widehat{\beta}}_{1}}{\sigma/\sqrt{S_{xx}}}}{\sqrt{\frac{(n - 2)s^{2}/\sigma^{2}}{n - 2}}} \sim t_{n - 2}.
\end{equation}

Simplifying the denominator, we obtain:

\begin{equation}\label{eq:auto231}
\frac{\frac{{\widehat{\beta}}_{1}}{\sigma/\sqrt{S_{xx}}}}{s/\sigma} \sim t_{n - 2}.
\end{equation}

SO :

\begin{equation}\label{eq:auto232}
\frac{{\widehat{\beta}}_{1}}{s/\sqrt{S_{xx}}} \sim t_{n - 2}.
\end{equation}

However, the Student\textquotesingle s t-statistic associated with the slope can be written in terms of the empirical correlation coefficient \(r\):

\begin{equation}\label{eq:auto233}
\frac{{\widehat{\beta}}_{1}}{s/\sqrt{S_{xx}}} = r\sqrt{\frac{n - 2}{1 - r^{2}}}.
\end{equation}

Thus, under the null hypothesis \(H_{0}:\rho = 0\), we obtain:

\begin{equation}\label{eq:auto234}
t_{obs} = r\sqrt{\frac{n - 2}{1 - r^{2}}} \sim t_{n - 2}.
\end{equation}

Therefore, the Pearson correlation test statistic follows a Student\textquotesingle s t-distribution with \(n - 2\) n degrees of freedom:

\begin{equation}\label{eq:auto235}
t_{obs} \sim t_{n - 2}
\end{equation}

This property justifies the use of Student\textquotesingle s t-distribution to test the significance of Pearson\textquotesingle s empirical correlation coefficient.

\subsection{Two integration results used in marginal likelihood}

In the demonstration of the marginal likelihood of the correlation coefficient \(\rho\), two integration results are used. The first allows integration with respect to the variable \(b\), while the second is involved in the Laplace approximation of the remaining integral.

We first consider the following integral:

\begin{equation}\label{eq:auto236}
I = \int_{0}^{+ \infty}b^{2n - 3}e^{- Ab^{2}}\,db,
\end{equation}

with :

\begin{equation}\label{eq:auto237}
A > 0.
\end{equation}

We want to show that:

\begin{equation}\label{eq:auto238}
\int_{0}^{+ \infty}b^{2n - 3}e^{- Ab^{2}}\,db = \frac{1}{2}A^{- (n - 1)}\Gamma(n - 1).
\end{equation}

To do this, we perform the variable change:

\begin{equation}\label{eq:auto239}
t = Ab^{2}.
\end{equation}

Therefore, we have:

\begin{equation}\label{eq:auto240}
b^{2} = \frac{t}{A},
\end{equation}

and therefore:

\begin{equation}\label{eq:auto241}
b = \left( \frac{t}{A} \right)^{1/2}.
\end{equation}

By differentiating, we obtain:

\begin{equation}\label{eq:auto242}
db = \frac{1}{2A^{1/2}}t^{- 1/2}\,dt.
\end{equation}

Let\textquotesingle s now transform the term \(b^{2n - 3}\). Since:

\begin{equation}\label{eq:auto243}
b = \left( \frac{t}{A} \right)^{1/2},
\end{equation}

SO :

\begin{equation}\label{eq:auto244}
b^{2n - 3} = \left( \frac{t}{A} \right)^{\frac{2n - 3}{2}}.
\end{equation}

SO :

\begin{equation}\label{eq:auto245}
b^{2n - 3} = t^{\frac{2n - 3}{2}}A^{- \frac{2n - 3}{2}}.
\end{equation}

Gold :

\begin{equation}\label{eq:auto246}
\frac{2n - 3}{2} = n - \frac{3}{2}.
\end{equation}

So :

\begin{equation}\label{eq:auto247}
b^{2n - 3} = t^{n - \frac{3}{2}}A^{- \left( n-\frac{3}{2} \right)}.
\end{equation}

Furthermore, since \(t = Ab^{2}\), we have:

\begin{equation}\label{eq:auto248}
e^{- Ab^{2}} = e^{- t}.
\end{equation}

The complete set then becomes:

\begin{equation}\label{eq:auto249}
I = \int_{0}^{+ \infty}t^{n - \frac{3}{2}}A^{- \left( n-\frac{3}{2} \right)}e^{- t}\frac{1}{2A^{1/2}}t^{- 1/2}\,dt.
\end{equation}

We group the powers of \(t\):

\begin{equation}\label{eq:auto250}
t^{n - \frac{3}{2}}t^{- \frac{1}{2}} = t^{n - 2}.
\end{equation}

We also group together the powers of \(A\):

\begin{equation}\label{eq:auto251}
A^{- \left( n-\frac{3}{2} \right)}A^{- \frac{1}{2}} = A^{- (n - 1)}.
\end{equation}

We then obtain:

\begin{equation}\label{eq:auto252}
I = \frac{1}{2}A^{- (n - 1)}\int_{0}^{+ \infty}t^{n - 2}e^{- t}\,dt.
\end{equation}

However, by definition of the Gamma function:

\begin{equation}\label{eq:auto253}
\Gamma(\alpha) = \int_{0}^{+ \infty}t^{\alpha - 1}e^{- t}\,dt.
\end{equation}

In our case:

\begin{equation}\label{eq:auto254}
t^{n - 2} = t^{(n - 1) - 1}.
\end{equation}

SO :

\begin{equation}\label{eq:auto255}
\alpha = n - 1.
\end{equation}

So :

\begin{equation}\label{eq:auto256}
\int_{0}^{+ \infty}t^{n - 2}e^{- t}\,dt = \Gamma(n - 1).
\end{equation}

The final result is:

\begin{equation}\label{eq:auto257}
\int_{0}^{+ \infty}b^{2n - 3}e^{- Ab^{2}}\,db = \frac{1}{2}A^{- (n - 1)}\Gamma(n - 1).
\end{equation}

This first result therefore allows us to explicitly integrate the variable \(b\) into the likelihood.

We now consider a second integral, used in the Laplace approximation:

\begin{equation}\label{eq:auto258}
J = \int_{- \infty}^{+ \infty}(t^{2} + c^{2})^{- m}\,dt,
\end{equation}

with :

\begin{equation}\label{eq:auto259}
c > 0,m > \frac{1}{2}.
\end{equation}

We want to show that:

\begin{equation}\label{eq:auto260}
\int_{- \infty}^{+ \infty}(t^{2} + c^{2})^{- m}\,dt \propto c^{- 2m + 1}.
\end{equation}

To do this, we perform the variable change:

\begin{equation}\label{eq:auto261}
t = cu.
\end{equation}

SO :

\begin{equation}\label{eq:auto262}
dt = c\,du,
\end{equation}

And :

\begin{equation}\label{eq:auto263}
t^{2} = c^{2}u^{2}.
\end{equation}

SO :

\begin{equation}\label{eq:auto264}
t^{2} + c^{2} = c^{2}u^{2} + c^{2}.
\end{equation}

We factor out \(c^{2}\):

\begin{equation}\label{eq:auto265}
t^{2} + c^{2} = c^{2}(u^{2} + 1).
\end{equation}

So :

\begin{equation}\label{eq:auto266}
(t^{2} + c^{2})^{- m} = \lbrack c^{2}(u^{2} + 1)\rbrack^{- m}.
\end{equation}

We separate the two factors:

\begin{equation}\label{eq:auto267}
\left\lbrack c^{2}(u^{2} + 1)\rbrack^{- m} = (c^{2})^{- m}(u^{2} + 1)^{- m}. \right.\
\end{equation}

As :

\begin{equation}\label{eq:auto268}
\left( c^{2})^{- m}=c^{- 2m} \right.,
\end{equation}

we obtain:

\begin{equation}\label{eq:auto269}
\left( t^{2} + c^{2})^{- m} = c^{- 2m}(u^{2} + 1)^{- m}. \right.\
\end{equation}

Substituting into the integral, we obtain:

\begin{equation}\label{eq:auto270}
J = \int_{- \infty}^{+ \infty}c^{- 2m}(u^{2} + 1)^{- m}c\,du.
\end{equation}

We group the powers of \(c\):

\begin{equation}\label{eq:auto271}
c^{- 2m}c = c^{- 2m + 1}.
\end{equation}

SO :

\begin{equation}\label{eq:auto272}
J = c^{- 2m + 1}\int_{- \infty}^{+ \infty}(u^{2} + 1)^{- m}\,du.
\end{equation}

The complete series:

\begin{equation}\label{eq:auto273}
\int_{- \infty}^{+ \infty}(u^{2} + 1)^{- m}\,du
\end{equation}

does not depend on \(c\). It can therefore be considered a constant with respect to \(c\). Consequently:

\begin{equation}\label{eq:auto274}
J \propto c^{- 2m + 1}.
\end{equation}

So :

\begin{equation}\label{eq:auto275}
\int_{- \infty}^{+ \infty}(t^{2} + c^{2})^{- m}\,dt \propto c^{- 2m + 1}.
\end{equation}

More specifically, we have:

\begin{equation}\label{eq:auto276}
\int_{- \infty}^{+ \infty}(t^{2} + c^{2})^{- m}\,dt = c^{- 2m + 1}\sqrt{\pi}\frac{\Gamma\left( m-\frac{1}{2} \right)}{\Gamma(m)}.
\end{equation}

However, within the framework of likelihood, only the terms that depend on \(c\), and therefore on \(\rho\), are retained. The other terms are absorbed into the constant of proportionality. This is why we simply retain:

\begin{equation}\label{eq:auto277}
\int_{- \infty}^{+ \infty}(t^{2} + c^{2})^{- m}\,dt \propto c^{- 2m + 1}.
\end{equation}

These two results serve to justify two essential steps in the proof: exact integration with respect to \(b\), followed by an asymptotic approximation of the remaining integral.

\subsection{The R code for the simulation}
\begin{lstlisting}[language=R]
# ============================================================
# Complete simulation: B-FBST Rubin / Pearson / Pearson Bootstrap
# B-FBST threshold: EV(H0) < 0.20
# MC = 500, R = 200
# ============================================================
library(MASS)
library(ggplot2)
library(dplyr)
library(tidyr)
# ============================================================

# 1. Generation of Rubin weights
# ============================================================
dirichlet_weights <- function(R){
  g <- rgamma(R, shape = 1, rate = 1)
  w <- g / sum(g)
  return(w)
}
# ============================================================

# 2. Posterior density of rho on a grid
# ============================================================
posterior_grid <- function(r, n, grid){
  eps <- 1e-8
  r <- max(min(r, 1 - eps), -1 + eps)
  grid <- pmin(pmax(grid, -1 + eps), 1 - eps)
  logdens <- ((n - 1) / 2) * log(1 - grid^2) -
    (n - 1.5) * log(1 - r * grid)
  logdens <- logdens - max(logdens, na.rm = TRUE)
  dens <- exp(logdens)
  dens[!is.finite(dens)] <- 0
  delta <- grid[2] - grid[1]
  dens <- dens / sum(dens * delta)
  return(dens)
}
# ============================================================

# 3. B-FBST Rubin method
# ============================================================
b_fbst_rubin <- function(x, y,
                         R = 200,
                         grid_size = 1501,
                         alpha_ev = 0.20){
  n <- length(x)
  grid <- seq(-0.999, 0.999, length.out = grid_size)
  delta <- grid[2] - grid[1]
  post_mat <- matrix(0, nrow = R, ncol = grid_size)
  r_boot <- numeric(R)
  for(b in 1:R){
    ind <- sample(1:n, n, replace = TRUE)
    r_b <- suppressWarnings(cor(x[ind], y[ind]))
    if(is.na(r_b) || !is.finite(r_b)){
      r_b <- 0
    }
    r_boot[b] <- r_b
    post_mat[b, ] <- posterior_grid(
      r = r_b,
      n = n,
      grid = grid
    )
  }
  w <- dirichlet_weights(R)
  post_rubin <- as.numeric(w %*% post_mat)
  post_rubin <- post_rubin / sum(post_rubin * delta)
  idx0 <- which.min(abs(grid - 0))
  pi0 <- post_rubin[idx0]
  tangent_region <- post_rubin > pi0
  ev_bar <- sum(post_rubin[tangent_region] * delta)
  EV <- 1 - ev_bar
  reject <- ifelse(EV < alpha_ev, 1, 0)
  return(list(
    method_name = "B-FBST Rubin",
    EV = EV,
    reject = reject,
    posterior = post_rubin,
    grid = grid,
    r_boot = r_boot,
    weights = w
  ))
}
# ============================================================

# 4. Classical Pearson test
# ============================================================
pearson_test <- function(x, y, alpha = 0.05){
  test <- cor.test(x, y, method = "pearson")
  reject <- ifelse(test$p.value < alpha, 1, 0)
  return(list(
    method_name = "Classical Pearson",
    r = as.numeric(test$estimate),
    p_value = test$p.value,
    reject = reject
  ))
}
# ============================================================

# 5. Bootstrap Pearson test
# ============================================================
pearson_bootstrap_test <- function(x, y,
                                   R = 200,
                                   alpha = 0.05){
  n <- length(x)
  r_star <- numeric(R)
  for(b in 1:R){
    ind <- sample(1:n, n, replace = TRUE)
    r_b <- suppressWarnings(cor(x[ind], y[ind]))
    if(is.na(r_b) || !is.finite(r_b)){
      r_b <- 0
    }
    r_star[b] <- r_b
  }
  CI <- quantile(
    r_star,
    probs = c(alpha / 2, 1 - alpha / 2),
    na.rm = TRUE
  )
  reject <- ifelse(CI[1] > 0 | CI[2] < 0, 1, 0)
  return(list(
    method_name = "Bootstrap Pearson",
    r_boot_mean = mean(r_star),
    CI_low = CI[1],
    CI_high = CI[2],
    reject = reject
  ))
}
# ============================================================

# 6. Data generation for each scenario
# ============================================================
generate_data <- function(scenario, n, rho = 0){
  Sigma <- matrix(c(1, rho, rho, 1), nrow = 2, ncol = 2)
  if(scenario == "S1"){
    dat <- mvrnorm(n, mu = c(0, 0), Sigma = Sigma)
  }
  if(scenario == "S2"){
    Z <- mvrnorm(n, mu = c(0, 0), Sigma = Sigma)
    U <- rchisq(n, df = 3)
    dat <- Z / sqrt(U / 3)
  }
  if(scenario == "S3"){
    eps <- 0.10
    g <- rbinom(n, size = 1, prob = eps)
    dat <- mvrnorm(n, mu = c(0, 0), Sigma = Sigma)
    out <- mvrnorm(n, mu = c(5, 5), Sigma = 4 * diag(2))
    dat[g == 1, ] <- out[g == 1, ]
  }
  if(scenario == "S4"){
    Z <- mvrnorm(n, mu = c(0, 0), Sigma = Sigma)
    dat <- exp(Z)
  }
  if(scenario == "S5"){
    x <- rnorm(n)
    y <- x^2 + rnorm(n)
    dat <- cbind(x, y)
  }
  if(scenario == "S6"){
    dat <- mvrnorm(n, mu = c(0, 0), Sigma = Sigma)
  }
  if(scenario == "S7"){
    dat <- mvrnorm(n, mu = c(0, 0), Sigma = Sigma)
  }
  if(scenario == "S8"){
    x <- rnorm(n)
    y <- rho * x + sqrt(1 + x^2) * rnorm(n)
    dat <- cbind(x, y)
  }
  if(scenario == "S9"){
    g <- rbinom(n, size = 1, prob = 0.30)
    dat <- matrix(0, nrow = n, ncol = 2)
    Sigma1 <- matrix(c(1, 0.20, 0.20, 1), nrow = 2)
    Sigma2 <- matrix(c(1, 0.80, 0.80, 1), nrow = 2)
    for(i in 1:n){
      if(g[i] == 0){
        dat[i, ] <- mvrnorm(1, mu = c(0, 0), Sigma = Sigma1)
      } else {
        dat[i, ] <- mvrnorm(1, mu = c(2, 2), Sigma = Sigma2)
      }
    }
  }
  if(scenario == "S10"){
    dat <- mvrnorm(n, mu = c(0, 0), Sigma = Sigma)
  }
  return(data.frame(
    x = dat[, 1],
    y = dat[, 2]
  ))
}
# ============================================================

# 7. Simulation design
# ============================================================
plan <- data.frame(
  scenario = c("S1", "S2", "S3", "S4", "S5",
               "S6", "S7", "S8", "S9", "S10"),
  distribution = c("Normal",
                   "Student",
                   "Contamination",
                   "Log-normal",
                   "Nonlinear",
                   "Large n, small rho",
                   "Small sample",
                   "Heteroscedasticity",
                   "Mixture of groups",
                   "Negative correlation"),
  n = c(30, 30, 30, 50, 50,
        200, 10, 50, 100, 50),
  rho = c(0.50, 0.50, 0.50, 0.50, 0,
          0.10, 0.50, 0.50, 0.50, -0.50)
)
# ============================================================

# 8. Monte Carlo simulation
# ============================================================
run_simulation <- function(MC = 500,
                           R = 200,
                           alpha_ev = 0.20,
                           alpha_pearson = 0.05){
  results <- data.frame()
  for(s in 1:nrow(plan)){
    scenario <- plan$scenario[s]
    distribution <- plan$distribution[s]
    n <- plan$n[s]
    rho <- plan$rho[s]
    correct_b_fbst <- numeric(MC)
    correct_pearson <- numeric(MC)
    correct_pearson_boot <- numeric(MC)
    EV_values <- numeric(MC)
    p_values <- numeric(MC)
    for(m in 1:MC){
      dat <- generate_data(
        scenario = scenario,
        n = n,
        rho = rho
      )
      test_b_fbst <- b_fbst_rubin(
        x = dat$x,
        y = dat$y,
        R = R,
        alpha_ev = alpha_ev
      )
      test_pearson <- pearson_test(
        x = dat$x,
        y = dat$y,
        alpha = alpha_pearson
      )
      test_pearson_boot <- pearson_bootstrap_test(
        x = dat$x,
        y = dat$y,
        R = R,
        alpha = alpha_pearson
      )
      reject_b_fbst <- test_b_fbst$reject
      reject_pearson <- test_pearson$reject
      reject_boot <- test_pearson_boot$reject
      EV_values[m] <- test_b_fbst$EV
      p_values[m] <- test_pearson$p_value
      if(rho == 0){
        correct_b_fbst[m] <- ifelse(reject_b_fbst == 0, 1, 0)
        correct_pearson[m] <- ifelse(reject_pearson == 0, 1, 0)
        correct_pearson_boot[m] <- ifelse(reject_boot == 0, 1, 0)
      } else {
        correct_b_fbst[m] <- ifelse(reject_b_fbst == 1, 1, 0)
        correct_pearson[m] <- ifelse(reject_pearson == 1, 1, 0)
        correct_pearson_boot[m] <- ifelse(reject_boot == 1, 1, 0)
      }
    }
    temp <- data.frame(
      scenario = scenario,
      distribution = distribution,
      n = n,
      rho = rho,
      B_FBST_Rubin = mean(correct_b_fbst) * 100,
      Pearson = mean(correct_pearson) * 100,
      Pearson_Bootstrap = mean(correct_pearson_boot) * 100,
      mean_EV = mean(EV_values),
      mean_pvalue = mean(p_values)
    )
    results <- rbind(results, temp)
    print(temp)
  }
  return(results)
}
# ============================================================

# 9. Running the simulation
# ============================================================
set.seed(123)
res <- run_simulation(
  MC = 500,
  R = 200,
  alpha_ev = 0.20,
  alpha_pearson = 0.05
)
print(res)
# ============================================================

# 10. Reshaping the results
# ============================================================
res_long <- res %>%
  select(scenario,
         distribution,
         B_FBST_Rubin,
         Pearson,
         Pearson_Bootstrap) %>%
  pivot_longer(
    cols = c(B_FBST_Rubin, Pearson, Pearson_Bootstrap),
    names_to = "method_name",
    values_to = "correct_decisions"
  )
# ============================================================

# 11. Plot 1: comparison by scenario
# ============================================================
ggplot(res_long,
       aes(x = scenario,
           y = correct_decisions,
           fill = method_name)) +
  geom_col(position = "dodge") +
  labs(
    title = "Comparison of correlation testing methods",
    subtitle = "B-FBST Rubin, classical Pearson, and bootstrap Pearson",
    x = "Scenario",
    y = "Correct decisions (%)",
    fill = "Method"
  ) +
  theme_minimal()
# ============================================================

# 12. Plot 2: performance by scenario type
# ============================================================
ggplot(res_long,
       aes(x = reorder(distribution, correct_decisions),
           y = correct_decisions,
           fill = method_name)) +
  geom_col(position = "dodge") +
  coord_flip() +
  labs(
    title = "Average performance by scenario type",
    subtitle = "B-FBST Rubin rule: EV(H0) < 0.20",
    x = "Scenario type",
    y = "Correct decisions (%)",
    fill = "Method"
  ) +
  theme_minimal()
\end{lstlisting}

\end{document}